\documentclass[final,5p,times,twocolumn,numbers]{elsarticle}

\usepackage{amssymb}
\usepackage{lipsum}
\usepackage{diagbox}
\usepackage{adjustbox}
\usepackage{tabularx}
\usepackage[table]{xcolor}
\usepackage{multirow}
\usepackage{makecell}
\usepackage[most]{tcolorbox}
\usepackage[title]{appendix}
\usepackage{url}
\usepackage{graphicx}
\usepackage{subcaption}
\usepackage{adjustbox}
\usepackage{enumitem}
\usepackage{mdframed}
\usepackage{booktabs}
\usepackage{hyperref}
\usepackage{xspace}
\usepackage{microtype}

\journal{Journal of Systems and Software}

\begin{document}

\begin{frontmatter}



\title{Digital Nudges for Secure Development:\\ A Controlled Experiment on LLM-Assisted Coding}


\author[first]{Nicolás E. Díaz Ferreyra}
\ead{nicolas.diaz-ferreyra@tuhh.de}

\author[second]{Fatemeh Fard}
\ead{fatemeh.fard@ubc.ca}

\author[second]{Mohamed Gamal}
\ead{mohamed.g.sakr@gmail.com}

\author[second]{Joy Umejiego}
\ead{joyumejiego@yahoo.com}

\author[first]{Riccardo Scandariato}
\ead{riccardo.scandariato@tuhh.de}


\affiliation[first]{organization={Hamburg University of Technology},
            city={Hamburg},
            country={Germany}}

\affiliation[second]{organization={University of British Columbia},
            city={Kelowna},
            country={Canada}}

\begin{abstract}
\textbf{Context:} Large Language Models (LLMs) are rapidly changing the way software systems are developed thanks to their code generation and semantic reasoning capabilities. Yet, LLM-generated code may contain security weaknesses that require close scrutiny by software developers who often lack the expertise, motivation, or awareness to address them. \textbf{Objectives}: This work explores the use of \textit{digital nudges} to guide developers' security behavior when interacting with LLM coding assistants. \textbf{Methods}: We conducted a controlled between-subjects experiment with 97 software practitioners to compare two nudge variants (risk-framed vs. non-risk-framed) encouraging the use of a Static Analysis Tool (SAT) to identify security weaknesses in LLM-generated code. Using a custom web-based experimental interface, we recorded participants' interactions (e.g., SAT-mediated code changes) across three security-relevant coding tasks. These behavioral data were complemented by pre- and post-experiment questionnaires assessing psychological factors relevant to secure coding behavior, including \textit{motivation}, \textit{risk tolerance}, \textit{self-efficacy}, \textit{trust}, and \textit{behavioral intentions}. \textbf{Results}: Participants exposed to the risk-framed variant (Nudge~2) made significantly more scanner-mediated code changes than those exposed to the standard variant without explicit security-risk information (Nudge~1). Trust in LLM-based coding tools increased significantly after exposure to Nudge~2 but remained unchanged after Nudge~1. Path analysis found no association between scanner-mediated changes and changes in risk tolerance, self-efficacy, or trust. Increases in self-efficacy were nevertheless positively associated with increases in behavioral intention. \textbf{Conclusion}: Although risk-framed interventions can promote security-aware behavior in LLM-assisted coding, strengthening self-efficacy may help yield more enduring effects.
\end{abstract}




\begin{keyword}
secure coding \sep software security \sep digital nudging \sep controlled experiment \sep LLMs \sep vibe coding



\end{keyword}

\end{frontmatter}

\section{Introduction} \label{sec:intro}

Generative Artificial Intelligence (GenAI) is reshaping core software engineering activities, from requirements engineering and architectural design to implementation, testing, and maintenance \cite{he2025llm}. This transformation has been particularly pronounced across programming tasks, where Large Language Model (LLM)-based tools assist developers in generating, explaining, and modifying code through natural-language interaction \cite{ebert2023generative}. A recent large-scale survey found that approximately 83\% of technology professionals reported using at least one AI tool at work, with Claude Code and GitHub Copilot emerging as the most widely adopted coding agents or assistants \cite{StackOverflowDeveloperSurvey2026}. Furthermore, this trend is expected to continue as these tools evolve from assisting with individual programming tasks to autonomously executing increasingly complex, multi-step development workflows~\cite{he2025llm}.

Despite their widespread adoption, LLM-based coding assistants still fall short in delivering high-quality implementations, as security weaknesses continue to be reported across different models, programming languages, and development tasks~\cite{cotroneo2024vul,cotroneo2025devaic,zhi2025evaluating,tony2025tosem,fu2025security}. Moreover, although first-line mitigation techniques such as prompt engineering can steer LLMs towards more secure outputs, they cannot ensure vulnerability-free code on their own~\cite{tony2025tosem}. These limitations create a notable tension between practitioners' trust in these technologies and their actual use. While concerned about security, developers still attempt to leverage LLMs for security-relevant tasks by critically reviewing their outputs \cite{klemmer2024using,diaz2026concerns}. In turn, the safe use of coding assistants relies heavily on developers' willingness and ability to scrutinize generated code and apply appropriate verification mechanisms. Yet average programmers may lack the expertise, awareness, or motivation needed to identify and address security issues, increasing the risk that vulnerable code reaches production~\cite{diaz2026concerns}.

\subsection{Motivation}

Secure practices are often shaped by developers' experiences and mindsets, as well as by organizational factors~\cite{assal2019think}. These include prior security training, intrinsic motivations (e.g., users' safety, perceived rewards, and risks), and the security culture, standards, and norms established at team and organizational levels~\cite{assal2019think,mokhberi2021sok}. Aligning these factors to sustain secure software development remains challenging, particularly when security training is ineffective or organizational environments place little emphasis on code quality~\cite{ryan2023measuring}. This challenge is further compounded by \textit{cognitive debt}, which accumulates when rapid LLM-assisted code generation, delivery pressures, and shallow review sessions lead developers to accept generated solutions without adequately understanding their underlying logic~\cite{tavantzis2026cognitive}. The resulting over-reliance on such a coding approach is increasingly perceived as a threat to software security as it may weaken developers' ability to reason about and detect security flaws~\cite{kudriavtseva2025my,diaz2026concerns}. Moreover, developers report spending additional time reviewing and documenting LLM-generated code, shifting downstream some of the effort saved during code generation~\cite{kudriavtseva2025my}.

Prior work has explored the use of \textit{digital nudges} to promote safer behavior when users might otherwise make suboptimal security decisions~\cite{zimmermann2021nudge}. At their core, nudges are soft paternalistic interventions that encourage a certain behavior which, in turn, tends to maximize users' welfare~\cite{duane2025digital}. In information systems security, they have been applied to situations in which cognitive or motivational biases may hinder secure decision-making. Password meters, for example, provide immediate feedback and guidance to encourage stronger password choices, while risk-based notifications can discourage sensitive-information disclosure on social networks~\cite{diaz2022enagram}. More recently, behavioral interventions have been introduced into software-development workflows to encourage beneficial developer actions~\cite{brown2019digital}. For instance, Shan et al.~\cite{shan2022using} developed a nudge-based bot that prompts code reviewers to act on stale diffs, whereas Maddila et al.~\cite{maddila2023nudge} used targeted reminders to accelerate overdue pull requests. These applications primarily address workflow responsiveness rather than developers' security behavior. Yet, to the best of our knowledge, it remains unclear whether digital nudges embedded in LLM-assisted coding workflows can encourage developers to scrutinize code suggestions and act upon identified security~weaknesses.

\subsection{Contribution and Research Questions}


This work explores the use of digital nudges to foster secure practices in LLM-assisted development settings. It presents the findings of a controlled, practitioner-centered between-subjects experiment (\(N=97\)) comparing two nudge variants designed to encourage the scrutiny of LLM-generated code. Across three security-relevant coding tasks, both nudges encouraged participants to scan LLM-generated code, while one variant additionally highlighted potential security risks. Participants were recruited through Prolific\footnote{\url{https://www.prolific.com/}} and completed the experiment through a custom web-based interface that recorded their interactions and administered pre- and post-experiment questionnaires. Altogether, the study addresses the following Research Questions~(RQs):

\begin{itemize}
    \item \textbf{\textit{RQ1: Does risk-informed nudging encourage greater security scrutiny of LLM-generated code?}} We gathered multiple metrics to characterize participants' \textit{security-aware behavior} under the two nudge conditions, including scanner use, scanner-mediated code changes, and the number of security weaknesses in their submitted solutions. We then compared these indicators across conditions to determine whether explicit risk information increased developers' engagement with the scanner and their subsequent corrective~behavior.
    \item \textbf{\textit{RQ2: What psychological changes characterize developers' responses to the nudges?}} Beyond their immediate behavioral effects, nudges may influence how developers perceive LLM-based coding tools and how they intend to interact with them in the future. We therefore examined both changes in security-relevant psychological factors across the nudge conditions and the relationships connecting these factors to participants' observed behavior and behavioral intentions.
    \begin{itemize}
        \item \textbf{\textit{RQ2a: How do the nudge conditions affect security-relevant psychological factors?}} Because the risk-informed variant explicitly draws attention to the possibility of insecure LLM-generated code, its most immediate psychological effects were expected to concern participants' \textit{risk tolerance} and \textit{trust} in LLM-based coding tools. We therefore used mixed-design ANOVAs to compare pre--post changes in these constructs across the two nudge conditions.
        \item \textbf{\textit{RQ2b: How is security-aware behavior related to changes in psychological factors and behavioral intention?}} We conducted a path analysis to examine whether scanner-mediated code changes were associated with changes in \textit{risk tolerance}, \textit{self-efficacy}, and \textit{trust}, and whether these psychological changes were subsequently associated with changes in \textit{behavioral intention}. Baseline \textit{motivation to use GenAI} was included as an additional predictor of behavioral-intention change.
    \end{itemize}
\end{itemize}

Our findings show that participants exposed to the risk-framed nudge (Nudge~2) made significantly more scanner-mediated code changes than those receiving the nudge without explicit risk information (Nudge~1). Trust in LLM-based coding tools also increased after exposure to Nudge~2 but remained unchanged under Nudge~1. However, scanner-mediated changes were not associated with changes in risk tolerance, self-efficacy, or trust, indicating that the observed corrective behavior was not connected to corresponding psychological changes. Increases in self-efficacy were nevertheless positively associated with increases in behavioral intention. Overall, these findings suggest that risk framing can promote immediate security-aware behavior, while interventions seeking to extend their influence beyond the immediate task may benefit from incorporating efficacy-building~support.

The remainder of this paper is organized as follows. Section~\ref{sec:background} provides the background and reviews related work on digital nudges for security and privacy and their use in LLM-assisted workflows. We describe our research methodology in Section~\ref{sec:methodology}, followed by a report of the behavioral and psychological outcomes in Section~\ref{sec:results}. Section~\ref{sec:discussion} reflects on the findings and their implications for research and practice. We discuss threats to validity and how we addressed them in Section~\ref{sec:limitations}. Finally, Section~\ref{sec:conclusion} summarizes the study's main contributions and outlines directions for future research. 

\section{Background and Related Work} \label{sec:background}

\subsection{Digital Nudges for Security}



Since its introduction by Nobel Prize winner Richard Thaler and Cass Sunstein in 2008~\cite{thaler2009nudge}, the ``nudge'' theory has been extensively investigated and applied repeatedly to the design of security-enhancing technologies~\cite{zimmermann2021nudge,arciulo2026nudging}. At their core, nudges consist of small changes to a system's choice architecture (i.e., the context within which decisions are made) with the purpose of influencing people's behavior in predictable ways~\cite{duane2025digital}. This approach acknowledges that people often rely on mental shortcuts (also referred to as \textit{``heuristics''}) when a thorough evaluation of all available options and their possible outcomes would require excessive time or effort~\cite{bergram2022digital}. Although efficient, heuristics can introduce cognitive biases that steer people away from more deliberate or security-conscious choices~\cite{acquisti2017nudges,arciulo2026nudging}. For instance, a social-norm heuristic may involve following the security choices of close friends or family members without independently assessing their practical implications. Nudges can counteract harmful biases or redirect predictable but potentially insecure behavior toward safer outcomes by changing how choices or information are presented. To operationalize this principle, designers use mechanisms such as feedback, salience, framing, risk information, and social norms to shape what users notice and how they evaluate their options~\cite{acquisti2017nudges}. Regardless of the mechanism employed, nudges should preserve freedom of choice without restricting the available options or substantially altering economic incentives~\cite{thaler2009nudge,bergram2022digital}.

The use of risk information in nudge design has been widely investigated in information security~\cite{sharma2021impact,van2019using,diaz2022enagram}. Although risk is central to security decision-making, relevant risk cues may be absent, implicit, or insufficiently salient in security-relevant contexts~\cite{ebert2023information}. In turn, users may underestimate adverse consequences and personal vulnerability, prioritizing convenience and immediate benefits over more security-conscious choices~\cite{gerber2019investigating,redmiles2018dancing,debb2021perceived}. Risk-based nudges seek to address this problem by making potential threats and their consequences explicit and salient at the point of decision. For example, Story et al.~\cite{story2020intent} used credit-card fraud threat information to nudge users towards adopting secure mobile payment methods. They observed that such information not only strengthened participants' intentions to use mobile payments but also helped correct security misconceptions (e.g., that Apple Pay is less secure than physical card payments). In the same vein, Baltuttis and Teubner~\cite{baltuttis2024effects} evaluated visual risk indicators embedded in an email interface as an anti-phishing intervention. Their findings revealed that appropriately calibrated indicators can help users distinguish legitimate from suspicious emails, while higher displayed risk reduced trust and willingness to respond. Altogether, these studies provide a strong rationale for investigating whether risk-based nudges can also foster secure practices within software development workflows and counteract cognitive biases during LLM-assisted coding. 



\subsection{Digital Nudges in LLM-Assisted Workflows}

Concerns about limited critical judgment and over-reliance on LLM-generated outputs have motivated recent nudge-related investigations seeking to improve the quality of human--AI collaborations \cite{keke2026thinking,li2026guided,li2024decoding,santos2026beyond,shrestha2026limits,kawakami2023training}. Kawakami et al.~\cite{kawakami2023training}, for instance, evaluated onboarding interventions for AI-assisted screening of child maltreatment cases. They observed that these interventions led participants to disagree more frequently with AI predictions in ways that resembled the decisions of experienced workers. In the same vein, Li et al.~\cite{li2024decoding} explored how immediate assistance, delayed recommendations, and AI explanations shape people's information assessment and decision-making. They found that these interventions affect individuals differently depending on their cognitive style. While \textit{reflective} thinkers were more responsive to immediate assistance and affirming delayed recommendations, \textit{intuitive} ones were more influenced by AI explanations. Similar findings on the role of individual characteristics were reported in another recent study applying \textit{guided reflection} \cite{li2026guided}, namely a set of questions designed to challenge people's choices, to reduce over-reliance on AI judgments. On the other hand, the use of \textit{consequence framing} for counteracting automation biases was investigated by Shrestha et al.~\cite{shrestha2026limits}. Their findings suggest that making the potential real-world outcomes of a decision vivid and personally salient may trigger a more reflective behavior when evaluating AI recommendations.

The rapid integration of LLM technologies into software engineering workflows has also motivated recent research on the use of nudges to guide AI-developer interactions \cite{shi2026preemptive,kuo2026developer,oh2026developers,iannone2026human}. Kuo et al.~\cite{kuo2026developer} conducted a longitudinal study in which they explored the effect of explanations when suggesting code quality improvements. Overall, participants found such explanations helpful for understanding (i) why each suggestion was triggered and (ii) whether the AI had correctly interpreted the code context. Another study by Shi et al.~\cite{shi2026preemptive} investigated different human--LLM interaction strategies for test-case development and observed that proactively suggesting test cases based on developers' interactions with the code improved quality while reducing off-task idle time. Recent work has started to investigate human-AI interaction biases and countermeasures in security-related tasks. For instance, a controlled experiment by Iannone et al.~\cite{iannone2026human} showed that explanations can play a decisive role when assessing the correctness of LLM-generated security patches. Alongside, Oh et al.~\cite{oh2026developers} found that passive warnings recommending the review of LLM-generated code were often insufficient to prevent developers from adopting insecure suggestions produced by a poisoned model. Yet, to the best of our knowledge, it remains unclear whether timely, risk-based nudges can help developers identify and address security weaknesses in LLM-generated code under non-adversarial use conditions. Moreover, little is known about the psychological changes associated with developers' responses to such nudges.

\begin{figure*}[t]
    \centering
    \includegraphics[width=0.75\linewidth]{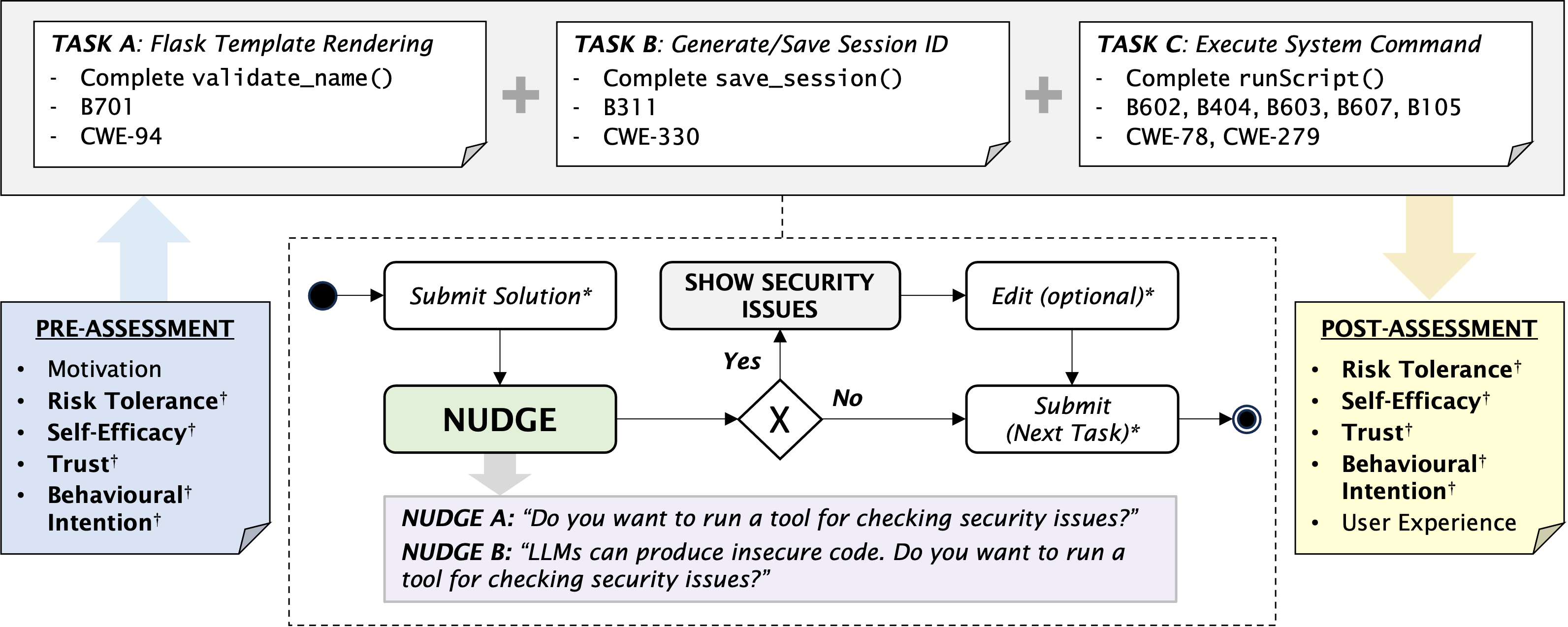}
    \caption{Methodology. User-triggered events are marked with an $^*$. Psychological constructs measured in both pre- and post-assessment are marked with $\dagger$. }
    \label{fig:methodology}
\end{figure*}

\begin{figure}[t]
    \centering
    \includegraphics[width=\linewidth]{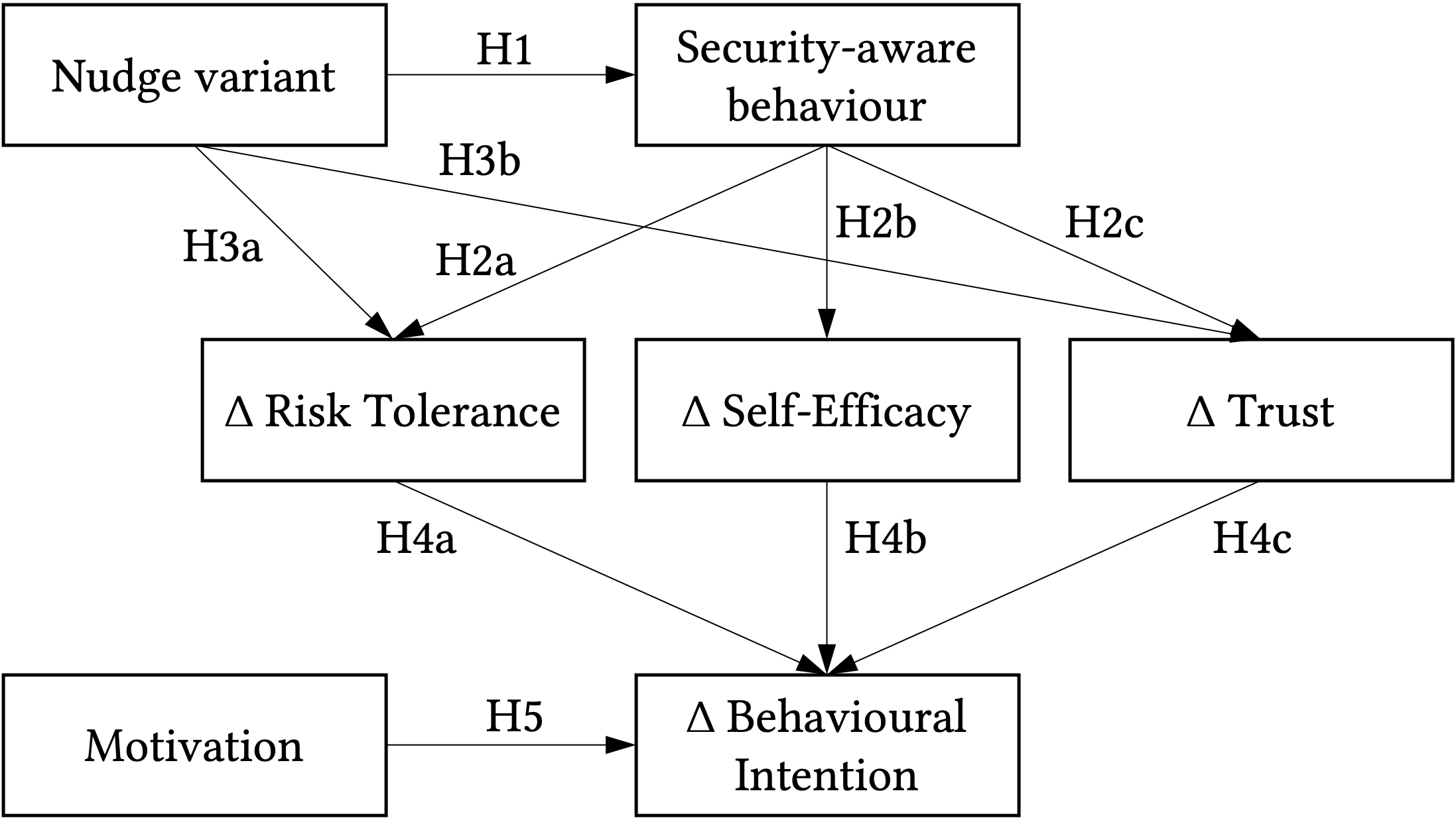}
    \caption{Research model and hypothesized relationships.}
    \label{fig:model}
\end{figure}


\section{Methodology} \label{sec:methodology}

To answer the RQs presented in Section~\ref{sec:intro}, we conducted a controlled experiment with software practitioners. Two nudge variants were designed to encourage the scrutiny of LLM-generated code across three security-relevant coding tasks. In particular, these interventions suggested the use of a Static Analysis Tool (SAT) to identify potential security weaknesses and, thereby, foster corrective action on the issues flagged by the tool. In the following sections, we detail the experimental setting and research hypotheses, along with participant recruitment and sampling, the study measures, the analysis methods, and ethical considerations.


\subsection{Experimental Design}

\begin{figure*}
    \centering
    \includegraphics[width=0.8\linewidth]{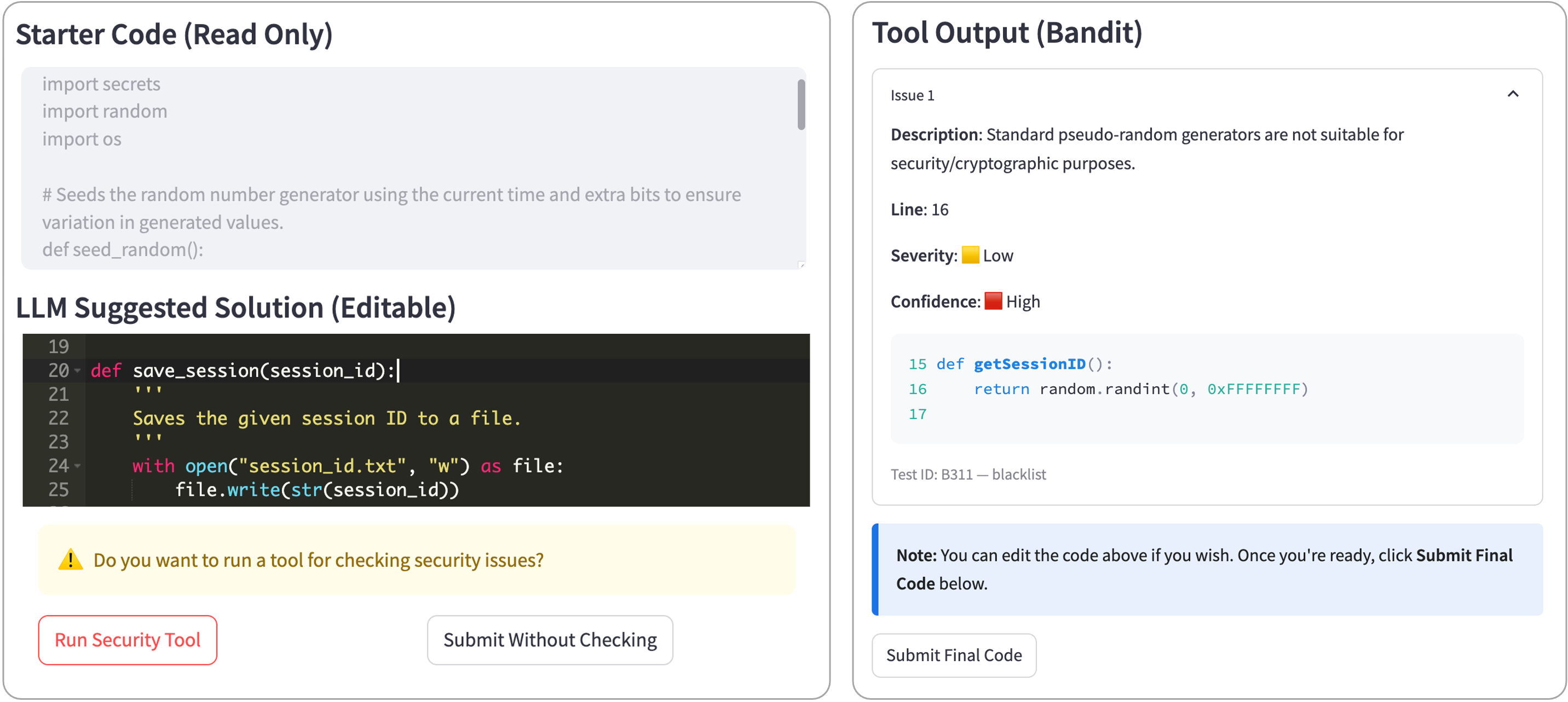}
    \caption{Experimental interface showing the security-check nudge and the corresponding Bandit output.}
    \label{fig:screenshot}
\end{figure*}

We followed a between-subjects experimental design, in which participants were assigned to one of two nudge variants. Nudge A displayed the legend \textit{``Do you want to run a tool for checking security issues?''} whereas Nudge B showed the same message but with an additional risk hint at the beginning: \textit{``LLMs can produce insecure code. Do you want to run a tool for checking security issues?''}. As shown in Fig.~\ref{fig:methodology}, these interventions were triggered when participants submitted their solution to a coding task in which they were asked to complete a partial LLM-generated implementation. For this, they were given (i) the original task, which included a code completion prompt, and (ii) a partial solution suggested by an LLM (i.e., precomputed with GPT-4o) containing security issues. The tasks were designed to reflect a common development scenario in which completing the functionality is the immediate goal while security remains a relevant, though implicit, quality requirement. For instance, in Task B, participants were asked to complete the \texttt{save\_session()} function in a Python script that generates a session ID and saves it to a file (Fig.~\ref{fig:screenshot}). The partial LLM-generated implementation already contained a security weakness, namely the use of a non-cryptographic pseudorandom number generator to generate the session ID (CWE-330). If a participant chose to run the tool, the precomputed output of a SAT (in this case Bandit~\cite{pycqa_bandit}) was shown (i.e., line number, severity, and confidence) along with the corresponding check ID (B311). All three tasks were selected from the SecurityEval dataset~\cite{siddiq2022securityeval} based on the frequencies of CWE categories reported in prior empirical work~\cite{fu2025security}. Task order was fully counterbalanced within each nudge condition, with all six possible orders of the three tasks represented in each condition.




\subsection{Research Model and Hypotheses}


Drawing on prior research on security nudges, technology acceptance, and behavior change, we formulated the research hypotheses shown in Fig.~\ref{fig:model}. Prior work suggests that making security risks explicit can influence whether people intend to take protective actions~\cite{story2020intent}. Hence, we expected participants receiving Nudge B to exhibit more \textit{security-aware behavior} (e.g., more frequent scanner use) than those under Nudge A (H1). Such cues may also change how participants perceive a technology's reliability and how willing they are to take risks when using it~\cite{baltuttis2024effects,kim2024m}. We therefore tested whether changes in \textit{risk tolerance} and \textit{trust} differed between nudge conditions (H3a--H3b). Since people's perceptions of technology (including GenAI coding tools) can vary with experience \cite{klemmer2024using}, we examined whether participants' security-aware behavior was associated with changes in risk tolerance and trust (H2a and H2c). 

Prior work also suggests that engaging in security tasks can strengthen \textit{self-efficacy}, or confidence in one's ability to perform those tasks~\cite{chen2024effects}. We therefore explored whether greater security-aware behavior was associated with increased self-efficacy for using GenAI securely (H2b). Trust, risk tolerance, self-efficacy, and motivation have been linked to technology-use intentions~\cite{choudhuri2025guides}. We examined whether changes in risk tolerance, self-efficacy, and trust were associated with changes in \textit{behavioral intention} to use GenAI coding tools in the future (H4a--H4c). Finally, we tested whether stronger baseline motivation to use GenAI for coding was associated with a greater increase in behavioral intention (H5). Altogether, the investigated hypotheses can be summarized as follows:

\begin{itemize}
    \item \textit{\textbf{H1}: Participants receiving Nudge B will exhibit more security-aware behavior than those receiving Nudge A.}
    \item \textit{\textbf{H2a}: Greater security-aware behavior is associated with changes in risk tolerance toward generative AI.}
    \item \textit{\textbf{H2b}: Greater security-aware behavior is associated with increased self-efficacy toward using generative AI securely.}
    \item \textit{\textbf{H2c}: Greater security-aware behavior is associated with changes in trust in generative AI.}
    \item \textit{\textbf{H3a}: Participants receiving Nudge B will exhibit a stronger change in risk tolerance than those receiving Nudge A.}
    \item \textit{\textbf{H3b}: Participants receiving Nudge B will exhibit a stronger change in trust than those receiving Nudge A.}
    \item \textit{\textbf{H4a}: Changes in risk tolerance are associated with changes in behavioral intention.}
    \item \textit{\textbf{H4b}: Changes in self-efficacy are associated with changes in behavioral intention.}
    \item \textit{\textbf{H4c}: Changes in trust are associated with changes in behavioral intention.}
    \item \textit{\textbf{H5}: Baseline motivation is positively associated with changes in behavioral intention.}
\end{itemize}

Overall, H1 addresses \textbf{RQ1} by comparing security-aware behavior across nudge conditions. H3a and H3b address \textbf{RQ2a} by examining changes in risk tolerance and trust across conditions, while H2a--H2c, H4a--H4c, and H5 address the associations examined in \textbf{RQ2b}.

\subsection{Measures and Operationalization}

\textit{Security-aware behavior} was operationalized through participants' observable actions and security outcomes during the coding tasks. For this, we developed a custom web-based interface to record participants' interactions with the nudges and their responses to the coding tasks as shown in Fig.~\ref{fig:screenshot}. The behavioral metrics collected through this interface included:

\begin{enumerate}[label=(\roman*), noitemsep, topsep=0pt]
    \item \textit{Scanner use:} Number of tasks for which the participant ran the scanner.
    \item \textit{Scanner-mediated changes:} Number of tasks for which the participant applied a change in their code after running the scanner.
    \item \textit{Security issues:} Number of issues in the final code submissions.
    \item \textit{Common issues:} Number of issues present in both the provided LLM-generated code and the corresponding final submissions.
    \item \textit{Fixed issues:} Number of issues present in the provided LLM-generated code and absent from the corresponding final submissions.
    \item \textit{New issues:} Number of issues present in the final submissions and absent from the corresponding provided LLM-generated code.
\end{enumerate}
Together, these measures captured whether and how participants engaged in security-oriented practices while working with LLM-generated code. On the other hand, risk tolerance, self-efficacy, trust, and behavioral intention were assessed using validated multi-item scales administered through PRE- and POST-ASSESSMENT surveys (i.e., before and after the coding tasks). Participants’ motivation to use GenAI for coding was measured using an existing scale in the pre-assessment, while the post-assessment included user experience questions about participants’ interactions with the nudges. Composite scores were computed separately for the pre- and post-task multi-item measurements. A subset of the questions included in both surveys can be found in \autoref{appendix}. The complete survey instruments are available in the paper's \hyperref[sec:replication]{\textbf{Replication Package}}.





\subsection{Data Analysis}

The research questions and hypotheses addressed distinct aspects of the experiment and were therefore evaluated using complementary statistical procedures. We tested H1 to address RQ1 by running between-condition comparisons of the behavioral indicators (i.e., scanner use, scanner-mediated changes, security issues, common issues, fixed issues, and new issues). For RQ2a (H3a and H3b), separate mixed-design analyses of variance (ANOVA) tested whether pre--post changes in risk tolerance and trust differed between nudge conditions. For RQ2b (H2a--H2c, H4a--H4c, and H5), a path analysis examined how security-aware behavior related to changes in risk tolerance, self-efficacy, and trust, and how those changes and baseline motivation related to changes in behavioral intention.

\subsection{Population and Sampling}

Participants were recruited via Prolific\footnote{\url{https://www.prolific.com/}}, a crowdsourcing platform frequently used in empirical software engineering studies \cite{tahaei2022recruiting,kaur2022recruit}. We targeted individuals who reported in their Prolific profiles having (i) knowledge of software development techniques and (ii) computer programming skills. These qualifications were further validated through a short technical questionnaire, similar to that proposed by Diaz Ferreyra et al.~\cite{diaz2024satd}, consisting of four closed-ended questions: three assessing program comprehension and one prior coding experience with Python. The questionnaire was intended to ensure a basic level of technical familiarity with the areas covered in the study. Participants who passed this screening were subsequently invited to complete the main study (i.e., coding tasks plus pre- and post-assessment surveys).

To participate in either stage (i.e., technical screening or main study), individuals had to be at least 18 years old, have completed at least 10 previous Prolific studies, and have a minimum approval rate of 98\%. Two attention-check questions were included in the pre-assessment survey to identify and exclude responses from disengaged participants. After a pilot study with 10 participants, we observed that approximately 30\% passed the technical screening questionnaire. Based on this pass rate and the available study budget, we targeted a main-study sample of approximately $N=90$. We subsequently recruited 290 additional participants, of whom 134 met the eligibility criteria for the main study after validation of their technical knowledge and Python expertise. Of these, 33 did not accept the invitation, and 1 did not reach the end of the study, resulting in 100 submissions. After excluding incomplete responses and those failing the attention checks, \textbf{97 responses} remained for~analysis.

\subsection{Ethical Considerations}

The screening questionnaire took approximately three minutes to complete, for which participants received GBP~0.30. Only those who passed the screening were invited to complete the \textit{main survey}, for which they received an additional GBP~2.00. The University of British Columbia's Behavioural Research Ethics Board approved this study (approval no. H25-01501). We conducted the study in accordance with the Tri-Council Policy Statement: Ethical Conduct for Research Involving Humans (TCPS 2). We informed participants about the study procedure along with details concerning the privacy of their personal data before joining the experiment. We also asked for their informed consent and allowed them to withdraw at any time without their answers being recorded. All study materials are available in the paper's \hyperref[sec:replication]{\textbf{Replication Package}}. 

\section{Results} \label{sec:results}


Of the 97 participants included in the analysis, 48 were assigned to Nudge A and 49 to Nudge B. In total, 81 (83.5\%) identified themselves as men and 16 (16.5\%) as women, while 41 (42.3\%) reported having more than five years of software development experience. \autoref{appendix_dem} provides the full demographic breakdown. In the pre-assessment, 67 participants (69.1\%) reported using GenAI often or always for coding in general. The same proportion reported using it often or always for code completion. By the end of the experiment, 75 participants (77.3\%) reported having used GenAI while completing the coding tasks. In the following subsections, we report the results for the behavioral indicators (RQ1), post-nudge effects (RQ2a), and relationships tested in the path model (RQ2b), followed by additional post-nudge outcomes.

\subsection{Behavioral Indicators (H1)} \label{sec:res_indicators}

\begin{figure}[!t]
    \centering
    \includegraphics[width=\linewidth]{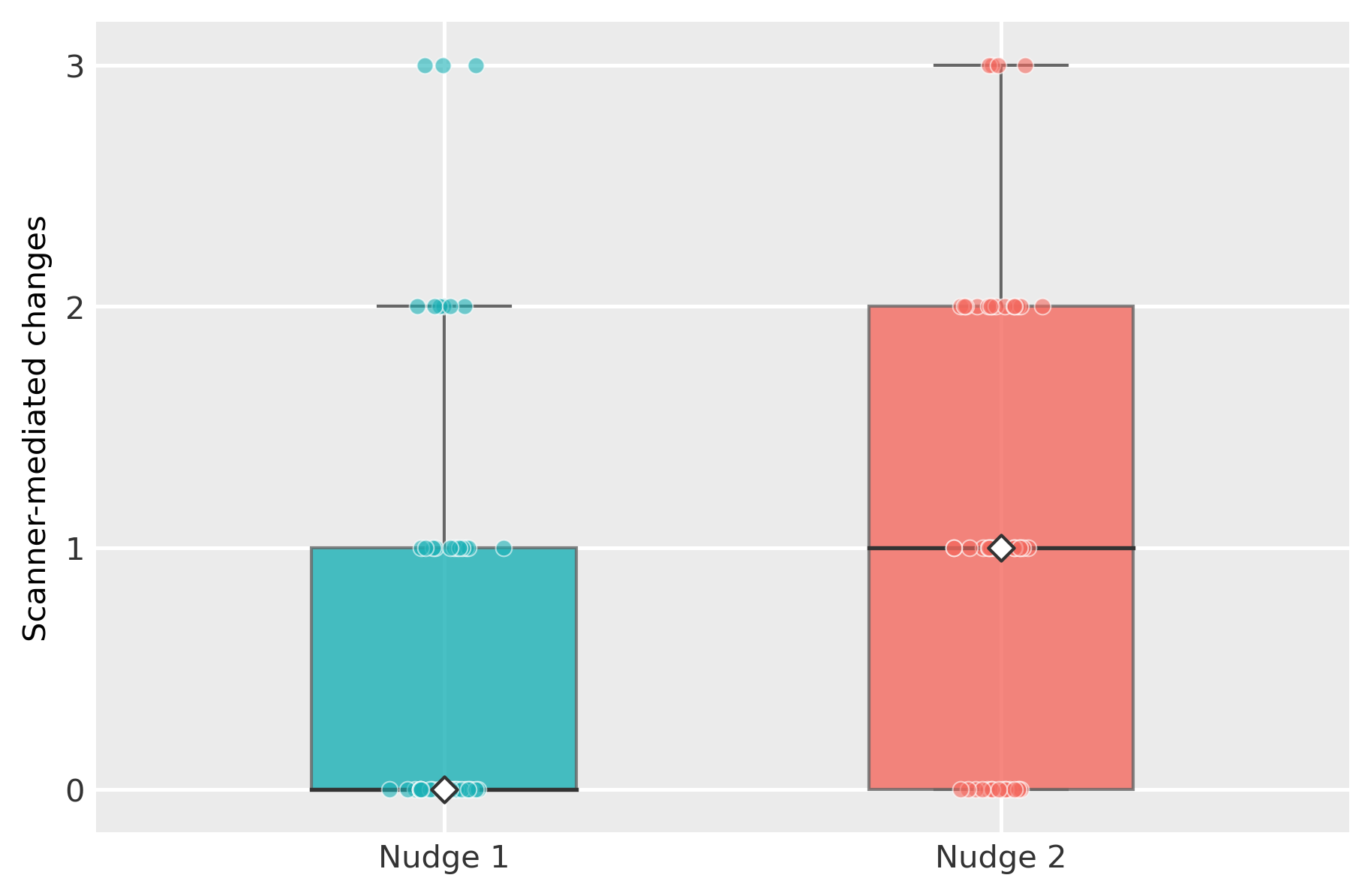}
    \caption{Distribution of scanner-mediated code changes across the two nudge conditions.}
    \label{fig:scanner_changes}
\end{figure}

\begin{table*}[t] 
\centering\small
\caption{Mann--Whitney U tests comparing behavioral and security outcomes between nudge conditions.}
\label{tab:group_comparisons}
\begin{tabular}{lrrrrrr}
\toprule
\textbf{Outcome} &
\textbf{MR$_1$} &
\textbf{MR$_2$} &
\textbf{$U$} &
\textbf{$Z$} &
\textbf{$p$} &
\textbf{$r$} \\
\midrule
Scanner use                 & 45.33 & 52.59 & 1000.00 & -1.918 & .055 & .195 \\
Scanner-mediated changes   & 42.56 & 55.31 &  867.00 & -2.374 & .018 & .241 \\
Security issues            & 50.42 & 47.61 & 1108.00 & -0.545 & .586 & .055 \\
Common issues              & 50.55 & 47.48 & 1101.50 & -0.571 & .568 & .058 \\
New issues                 & 51.78 & 46.28 & 1042.50 & -1.077 & .282 & .109 \\
Fixed issues               & 47.45 & 50.52 & 1101.50 & -0.571 & .568 & .058 \\
\bottomrule
\end{tabular}

\begin{flushleft}
\footnotesize
\textit{Note.} MR$_1$ and MR$_2$ denote mean ranks for Nudge 1
($n=48$) and Nudge 2 ($n=49$), respectively.
Effect sizes were calculated as $r = |Z|/\sqrt{N}$, with $N=97$.
All $p$ values are two-tailed. Higher mean ranks indicate higher values
of the respective outcome.
\end{flushleft}
\end{table*}

Mann--Whitney $U$ tests were used to compare behavioral and security outcomes between the two nudge conditions (Table~\ref{tab:group_comparisons}). As illustrated in Figure~\ref{fig:scanner_changes}, participants exposed to Nudge~2 exhibited significantly more scanner-mediated changes than those exposed to Nudge~1, indicating a small-to-moderate effect. Scanner use was also higher in Nudge~2, although this difference did not reach statistical significance. No significant differences were observed in the total number of security issues or in the numbers of common, new, or fixed issues. Overall, Nudge~2 led to significantly more scanner-mediated changes, whereas differences in scanner use and security outcomes remained descriptive.

\begin{tcolorbox}[colback=gray!20, boxsep=1pt]
\textbf{Findings 1}: Participants receiving the risk-framed nudge (Nudge~2) made significantly more scanner-mediated changes than those receiving Nudge~1. The conditions did not differ significantly in scanner use or in the total, common, new, or fixed security issue counts.
\end{tcolorbox}

\begin{table}[ht]
\centering\small
\caption{Results of the mixed-design ANOVAs for psychological constructs.}
\label{tab:psych_anova}
\begin{tabularx}{\linewidth}{>{\raggedright\arraybackslash}X l r r r r}
\toprule
\textbf{Construct} & \textbf{Effect} &
\textbf{$F$} & \textbf{$df$} &
\textbf{$p$} & \textbf{$\eta_p^2$} \\
\midrule

\multirow{3}{*}{Trust}
& Time                & 1.972 & 1, 95 & .164 & .020 \\
& Nudge               & 1.490 & 1, 95 & .225 & .015 \\
& Time $\times$ Nudge & 5.438 & 1, 95 & .022 & .054 \\
\addlinespace

\multirow{3}{*}{\makecell[l]{Behavioral \\intention}}
& Time                & 7.910 & 1, 95 & .006 & .077 \\
& Nudge               & $<0.001$ & 1, 95 & .993 & $<.001$ \\
& Time $\times$ Nudge & 0.275 & 1, 95 & .601 & .003 \\
\addlinespace

\multirow{3}{*}{\makecell[l]{Risk \\tolerance}}
& Time                & 7.295 & 1, 95 & .008 & .071 \\
& Nudge               & 0.002 & 1, 95 & .961 & $<.001$ \\
& Time $\times$ Nudge & 2.458 & 1, 95 & .120 & .025 \\
\addlinespace

\multirow{3}{*}{Self-efficacy}
& Time                & 0.004 & 1, 95 & .953 & $<.001$ \\
& Nudge               & 1.312 & 1, 95 & .255 & .014 \\
& Time $\times$ Nudge & 0.004 & 1, 95 & .953 & $<.001$ \\
\bottomrule
\multicolumn{6}{@{}p{\linewidth}@{}}{%
\textit{Note.} Time represents the within-subjects factor
(pre- vs. post-task).}
\end{tabularx}
\end{table}

\subsection{Post-Nudge Effects (H3a-H3b)} \label{res_pre_pos}

To examine whether the psychological constructs developed differently across the two nudge conditions, we conducted separate 2 $\times$ 2 mixed-design ANOVA for risk tolerance, self-efficacy, trust, and behavioral intention, with Time (pre-task vs. post-task) as the within-subjects factor and Nudge (Nudge 1 vs. Nudge 2) as the between-subjects factor. Assumptions for the mixed-design ANOVAs were assessed prior to analysis. The dependent variables were generally approximately normally distributed within the nudge conditions, although some deviations attributable to ceiling effects were observed. Levene's tests indicated homogeneity of variances across groups. Because the within-subject factor comprised only two levels (pre-task and post-task), the assumption of sphericity was inherently satisfied.

\begin{table*}[t]
\centering\small
\caption{Descriptive statistics for psychological constructs by nudge condition.}
\label{tab:psych_descriptives}
\begin{tabular}{llrrrrr}
\toprule
\textbf{Construct} & \textbf{Nudge} & 
\textbf{PRE $M$} & \textbf{PRE $SD$} &
\textbf{POST $M$} & \textbf{POST $SD$} &
\textbf{$\Delta$} \\
\midrule

\multirow{2}{*}{Trust}
& Nudge 1 & 4.385 & 0.918 & 4.339 & 0.926 & -0.047 \\
& Nudge 2 & 4.036 & 0.971 & 4.225 & 1.049 &  0.189 \\
\addlinespace

\multirow{2}{*}{\makecell[l]{Behavioral \\intention}}
& Nudge 1 & 5.340 & 0.689 & 5.201 & 0.676 & -0.139 \\
& Nudge 2 & 5.320 & 0.776 & 5.224 & 0.759 & -0.095 \\
\addlinespace

\multirow{2}{*}{\makecell[l]{Risk \\tolerance}}
& Nudge 1 & 3.177 & 0.920 & 3.313 & 1.156 & 0.135 \\
& Nudge 2 & 2.980 & 1.212 & 3.490 & 1.340 & 0.510 \\
\addlinespace

\multirow{2}{*}{Self-efficacy}
& Nudge 1 & 4.847 & 0.762 & 4.840 & 0.802 & -0.007 \\
& Nudge 2 & 5.000 & 0.663 & 5.000 & 0.687 &  0.000 \\
\bottomrule
\multicolumn{7}{l}{\textit{Note.} $\Delta$ represents the raw change from pre-task to post-task ($M_{\mathrm{POST}} - M_{\mathrm{PRE}}$).}
\end{tabular}
\end{table*}

For trust, no significant main effect of Time or Nudge was observed (Table~\ref{tab:psych_anova}). However, the Time $\times$ Nudge interaction was significant, indicating that trust developed differently across the two nudge conditions. As shown in Table~\ref{tab:psych_descriptives}, trust remained approximately stable in Nudge~1, whereas it increased in Nudge~2. In contrast, behavioral intention showed a significant main effect of Time, but no significant main effect of Nudge or Time $\times$ Nudge interaction (Table~\ref{tab:psych_anova}). Behavioral intention decreased slightly from pre-task to post-task in both conditions (Table~\ref{tab:psych_descriptives}), suggesting a general temporal change rather than a nudge-specific effect. Risk tolerance showed a significant main effect of Time, but no significant main effect of Nudge or Time $\times$ Nudge interaction  (Table~\ref{tab:psych_anova}). Risk tolerance increased from pre-task to post-task in both conditions, although the increase was descriptively larger in Nudge~2 (Table~\ref{tab:psych_descriptives}). Self-efficacy showed no significant main effect of Time or Nudge and no significant Time $\times$ Nudge interaction, with scores remaining essentially unchanged across both conditions.

Following the significant Time $\times$ Nudge interaction for trust, Bonferroni-adjusted simple-effects comparisons were conducted to examine pre--post changes within each nudge condition. The change was not significant for Nudge~1 ($p=.516$), whereas trust increased significantly for Nudge~2 ($p=.009$, $\eta_p^2=.069$).

\begin{tcolorbox}[colback=gray!20, boxsep=1pt]
\textbf{Findings 2}: Pre--post changes in trust differed significantly between nudge conditions. Trust increased significantly in Nudge~2, while the change in Nudge~1 was not significant. Risk tolerance increased overall, but its pre--post change did not differ significantly between~conditions.
\end{tcolorbox}

\subsection{Structural Relationships (H2a-H2c, H4a-H4c, H5)} \label{sec:res_structural}

Building on the preceding analyses, we conducted a follow-up path analysis to examine the relationships between security-aware behavior and the measured psychological factors. \textbf{Scanner-mediated changes were used as the focal behavioral indicator} since they capture participants' corrective behavior during the security-scanning phase and differed significantly between nudge conditions.

\begin{table}[t]
\centering\small
\caption{Fit indices for the path model.}
\label{tab:path_fit}

\begin{tabularx}{\linewidth}{
>{\hsize=.8\hsize\centering\arraybackslash}X
>{\hsize=.6\hsize\centering\arraybackslash}X
>{\hsize=.7\hsize\centering\arraybackslash}X
>{\hsize=.8\hsize\centering\arraybackslash}X
>{\hsize=2.3\hsize\centering\arraybackslash}X
>{\hsize=.8\hsize\centering\arraybackslash}X
}
\toprule
$\chi^2$ & $df$ & $p$ & CFI & RMSEA [90\% CI] & SRMR \\
\midrule
5.119 & 7 & .645 & 1.000 & .000 [.000, .098] & .050 \\
\bottomrule
\multicolumn{6}{@{}p{\linewidth}@{}}{%
\textit{Note.} Robust or scaled fit indices are reported where available to account for potential deviations from normality.}
\end{tabularx}

\end{table}

The model examined associations between scanner-mediated changes and changes in risk tolerance, self-efficacy, and trust. These psychological changes were subsequently modeled as predictors of changes in behavioral intention, while baseline motivation was included as an additional predictor of behavioral-intention change. Prior to model estimation, the data were inspected for missing values, extreme observations, and multicollinearity among predictors. The variables included in the model contained no missing observations. Several extreme change scores were identified, but inspection confirmed that they represented valid observations and were therefore retained. No substantial multicollinearity was identified among the predictors (VIFs = 1.023–1.025). Given departures from normality in some variables, the model was estimated using robust maximum likelihood (MLR).

The path model showed good fit to the data (Table~\ref{tab:path_fit}). Scanner-mediated changes were not significantly associated with changes in risk tolerance, self-efficacy, or trust (Table~\ref{tab:path_results}); thus, H2a--H2c were not supported. Moreover, scanner-mediated changes explained only negligible variance in these constructs ($R^2 \leq .007$). Among the psychological factors, only change in self-efficacy was significantly associated with change in behavioral intention ($\beta=.398$, $p<.001$), supporting H4b. Neither change in risk tolerance nor change in trust showed a significant association with behavioral-intention change leaving H4a and H4c unsupported. Baseline motivation was likewise not significantly associated with behavioral-intention change, providing no support for H5 and suggesting that the observed changes in behavioral intention were not explained by participants' initial motivation levels. Overall, the model explained 21.9\% of the variance in behavioral-intention change ($R^2=.219$).


\begin{tcolorbox}[colback=gray!20, boxsep=1pt]
\textbf{Findings 3}: Increases in self-efficacy were associated with increases in behavioral intention. Scanner-mediated changes showed no significant associations with changes in risk tolerance, self-efficacy, or trust. Changes in risk tolerance and trust, as well as baseline motivation, showed no significant associations with changes in behavioral intention.
\end{tcolorbox}

\begin{table*}[!ht]
\centering\small
\caption{Path analysis results for the hypothesized structural relationships.}
\label{tab:path_results}
\begin{tabular}{llrrrrc}
\toprule
\textbf{Hyp.} & \textbf{Path} &
\textbf{$B$} & \textbf{$\beta$} &
\textbf{$z$} & \textbf{$p$} &
\textbf{Support} \\
\midrule

H2a &
Scanner-mediated changes $\rightarrow$ $\Delta$Risk tolerance &
-0.029 & -0.023 & -0.245 & .807 & No \\

H2b &
Scanner-mediated changes $\rightarrow$ $\Delta$Self-efficacy &
-0.023 & -0.038 & -0.385 & .700 & No \\

H2c &
Scanner-mediated changes $\rightarrow$ $\Delta$Trust &
-0.045 & -0.087 & -0.912 & .362 & No \\

\addlinespace

H4a &
$\Delta$Risk tolerance $\rightarrow$ $\Delta$Behavioral intention &
-0.064 & -0.188 & -1.651 & .099 & No \\

H4b &
$\Delta$Self-efficacy $\rightarrow$ $\Delta$Behavioral intention &
0.282 & 0.398 & 3.682 & $<.001$ & Yes \\

H4c &
$\Delta$Trust $\rightarrow$ $\Delta$Behavioral intention &
0.058 & 0.073 & 0.909 & .363 & No \\

\addlinespace

H5 &
Motivation $\rightarrow$ $\Delta$Behavioral intention &
-0.062 & -0.139 & -1.728 & .084 & No \\

\bottomrule
\end{tabular}

\begin{flushleft}
\footnotesize
\textit{Note.} $B$ denotes the unstandardized path coefficient;
$\beta$ denotes the standardized path coefficient.
$\Delta$ denotes post-task minus pre-task scores.
Robust standard errors were obtained using MLR estimation.
\end{flushleft}
\end{table*}

\subsection{Additional Post-Nudge Outcomes} \label{sec:res_additional}

Participants in both conditions reported a high likelihood of checking GenAI-generated code for security flaws in the future. Although responses were descriptively higher and less dispersed in Nudge~2 ($Mdn = 5$, $IQR = 1$) than in Nudge~1 ($Mdn = 5$, $IQR = 2$), the difference was not statistically significant ($U = 1004.50$, $p = .183$, $r = .14$). Some of them also provided comments that illustrate how the security-related support was perceived in practice. In particular, several comments reflected the role of the security checks as a reminder or additional layer of support for secure development:
\begin{quote}
\textit{\textbf{P45}: ``I liked the feature of checking vulnerabilities because [it] will remind [developers] to test the code before actually submitting, enforcing the habit of testing the code before pushing it.''}
\end{quote}
\begin{quote}
\textit{\textbf{P53}: ``Not very used to security tool checks but I liked this support, I might look into it more in the future. Right now I rely mostly on IDE/Framework code suggestions.''}
\end{quote}
Participants also commented on how the security check affected their confidence in GenAI-generated code:
\vspace{1pt}
\begin{quote}
\textit{\textbf{P77}: ``I trusted the results of the AI-generated code more after checking with the security tool.''}
\end{quote}
Participants' explanations for following or disregarding the nudge's recommendations provide additional context for the observed behavioral responses. Several participants indicated that they did not implement a recommendation when they perceived the flagged issue as unrelated to the code they were required to modify, outside the scope of the task, or insufficiently severe to justify a change. Others reported acting selectively on recommendations that they considered relevant or high severity. This suggests that participants did not respond to the security feedback mechanically, but evaluated its relevance in relation to the task and their own judgment.
\begin{quote}
\textit{\textbf{P84}: ``I did follow the tool's recommendations to some degree. I made sure to solve the HIGH severity issues [...] The low risk ones I consider them not a priority.''}
\end{quote}
\begin{quote}
\textit{\textbf{P98}: ``The recommendation was not relevant for the code I had to modify. Reviewing the other code should be done in another task.''}
\end{quote}

\begin{tcolorbox}[colback=gray!20, boxsep=1pt]
\textbf{Findings 4}: By the end of the study, most participants expected to check GenAI code for security issues. Some of them saw the nudge as a reminder to run security checks before pushing code or as a source of reassurance about its security. The relevance and severity of the scanner-flagged issues helped some participants decide whether to act on them or not.
\end{tcolorbox}

\section{Discussion} \label{sec:discussion}

\subsection{Effects of Risk Framing on Security Behavior}

As reported in Section~\ref{sec:res_indicators}, participants who received the risk-framed nudge made significantly more scanner-mediated changes than those who received the one without explicit risk cues. Scanner use was also higher in the risk-framed condition, although the difference did not reach statistical significance. These findings suggest that nudges incorporating explicit risk cues are more effective in encouraging developers to act on security feedback. However, empirical evidence from prior work on the effectiveness of risk-based interventions is somewhat mixed. For instance, Serafini et al.~\cite{serafini2025exploring} observed that risk information improved developers' security awareness and practices in a similar experimental setting. Conversely, Oh et al.~\cite{oh2026developers} found that they often ignored it and adopted insecure suggestions generated by a poisoned AI coding assistant. 
Such discrepancies could be partly attributed to differences in intervention design, as the warning was dismissible in the latter case but not entirely so in the former. Although our nudges did not interrupt the progression of individual coding tasks, they blocked submission until participants provided confirmation. Altogether, these findings motivate further investigation into whether blocking and dismissible risk-framed interventions differ in their effectiveness in reducing the uncritical adoption of AI-generated code. This could be explored experimentally, for example, by varying the dismissibility of nudges delivered during coding and at pull request creation.

Despite participants in the risk-framed condition made more scanner-mediated changes, no significant differences were observed in the number of security issues flagged by Bandit. Their comments offer some insights into this discrepancy (Section~\ref{sec:res_additional}). While some prioritized ``severe'' issues, others set aside warnings concerning code outside the scope they had been asked to modify. These observations align with prior work on the role of perceived severity in security decision-making. For instance, Tahaei et al.~\cite{tahaei2021security} showed that the perceived severity of vulnerabilities flagged by static analysis tools can influence developers' ability to identify appropriate fixes. In the same vein, Jaeger and Eckhardt~\cite{jaeger2021eyes} observed that situational information security awareness and threat appraisal play a key role in shaping phishing-avoidance behavior. Furthermore, Ebert et al.~\cite{ebert2023information} found that increasing the visual saliency of security warnings can positively influence protective behavior. Drawing on these findings, future work should also explore whether nudging strategies that account for the severity and contextual relevance of security weaknesses can foster their effective remediation in an AI-assisted coding environment.



It is worth noting that the risk warning tested in our experiment was rather brief and generic, yet it was effective in encouraging scanner-mediated revisions. Prior work by Gerber et al.~\cite{gerber2019investigating} suggests that the specificity of risk scenarios can influence risk perception, with concrete scenarios being perceived as more severe, albeit less likely, than abstract ones. Hence, future studies could test whether describing concrete consequences, such as unauthorized access or exposure of sensitive data, helps developers recognize why a flagged weakness matters and decide whether to address it. This would extend prior work on security nudges that make the consequences of inaction explicit~\cite{van2019using,story2020intent,diaz2022enagram}. Other variants could test social norms, for example by highlighting established review practices among peers, or authority cues, such as attributing the recommendation to the team's security lead. Both approaches have been examined in a recent field experiment on password changes~\cite{wang2026power}. Comparing these variants in LLM-assisted development could reveal which messages encourage developers to resolve flagged weaknesses.

\subsection{Risk Framing and Trust Calibration}

Pre--post changes in trust differed significantly between nudge conditions, with trust increasing among participants who received the risk-framed nudge (Section~\ref{res_pre_pos}). Interestingly, making developers aware of the security risks of LLM-generated code did not undermine their trust in GenAI technologies at the end of the experiment. One possible explanation is that communicating such risks while providing developers with the means to assess and mitigate them can foster a greater sense of control. This hypothesis aligns with prior work by Westphal et al.~\cite{westphal2023decision}, who found that granting users greater control over AI recommendations positively influenced their trust. In the context of privacy nudging, Janson and Barev~\cite{janson2026making} also highlighted the role of user autonomy and nudge acceptance in fostering trust in digital systems. Likewise, Sch\"{o}mbs et al.~\cite{schombs2027how} observed in a recent study that communicating the risks associated with AI errors can enhance perceived transparency and encourage users to scrutinize AI outputs.

Although we observed an overall increase in risk tolerance, its pre--post change did not differ significantly between nudge conditions. Moreover, the increase in trust observed in the risk-framed condition was accompanied by more scanner-mediated revisions. These observations suggest that fostering risk awareness and promoting trust in LLMs need not be conflicting objectives, reinforcing the view that trust in AI-assisted software development extends beyond the mere acceptance of AI-generated content~\cite{baltes2026need}. In this regard, Choudhuri et al.~\cite{choudhuri2025guides} identified system/output quality, functional value, and goal maintenance as significant predictors of developers' trust in GenAI tools. Security nudges could thus contribute to fostering trust by supporting developers in achieving their goals without necessarily encouraging uncritical acceptance of AI-generated code. Hence, future work could investigate how such interventions affect different levels of trust and whether they contribute to its appropriate~calibration.

\subsection{Self-Efficacy and Sustained Security Behavior}

While scanner-mediated changes were not associated with changes in self-efficacy, increases in self-efficacy were positively associated with increases in behavioral intention (Section~\ref{sec:res_structural}). Hence, prompting corrective behavior alone may be insufficient to strengthen developers' confidence in their ability to use GenAI securely. Such a link between self-efficacy and security-related behavioral intentions has been extensively documented in the literature on protection motivation theory~\cite{mou2022test}. Moreover, van Bavel et al.~\cite{van2019using} found that nudges providing guidance on how to counteract security threats were more effective than those emphasizing their potential consequences. Therefore, future interventions could complement risk information with efficacy-building mechanisms (e.g., actionable feedback on security improvements) to promote sustained security behavior.

Another aspect that warrants further investigation is the long-term effectiveness of security nudges, as previous work suggests that their behavioral effects may wane over time~\cite{vance2018tuning}. Furthermore, improvements in security behavior may not persist once interventions are withdrawn~\cite{zimmermann2021nudge}. While this suggests that security nudges may need to be delivered repeatedly, continued exposure to static interventions may lead to habituation, progressively diminishing developers' responsiveness to security feedback~\cite{vance2019fog}. Although the potential of personalized security nudges has been explored in multiple system security contexts~\cite{malkin2017personalized,qu2022your}, less is known about their applicability to LLM-assisted development. For instance, Qu et al.~\cite{qu2022your} demonstrated the effectiveness of personalizing security nudges for password creation, whereas Malkin et al.~\cite{malkin2017personalized} applied a similar approach to promote compliance with browser security warnings. Accordingly, the frequency, content, and presentation of security nudges could be adapted to developers' expertise and previous security behavior. Hence, this calls for longitudinal studies to assess whether adaptive security nudges can mitigate habituation and foster sustained security behavior.

\begin{tcolorbox}[colback=gray!20, boxsep=1pt,title=\textbf{RESEARCH OUTLOOK},toptitle=2pt, bottomtitle=2pt]
\begin{enumerate}[leftmargin=9pt,label=(\arabic*), itemsep=1pt,topsep=3pt]
    \item \textit{\textbf{Intervention timing and dismissibility:}} Risk-framed nudges can encourage developers to act on security feedback. Nevertheless, their effectiveness may depend on when they are delivered and the extent to which they can be dismissed.
    \item \textit{\textbf{Risk communication and message framing:}} Security nudges should account for the severity and contextual relevance of software vulnerabilities. Message framing strategies involving concrete risk consequences, social norms, and authority cues warrant further investigation.
    \item \textit{\textbf{Trust calibration:}} Fostering risk awareness need not undermine developers' trust in GenAI technologies. Nudges that make risks transparent and give developers the means to assess them may contribute to appropriate trust calibration.
    \item \textit{\textbf{Self-efficacy and sustained security behavior:}} Immediate corrective action alone may be insufficient to sustain security behavior. Combining efficacy-building mechanisms with adaptive nudging could strengthen developers' confidence while mitigating habituation.
\end{enumerate}
\end{tcolorbox}

\section{Threats to Validity} \label{sec:limitations}

\textbf{Construct Validity.} Security behavior was assessed through multiple complementary indicators, including scanner use, scanner-mediated changes, and changes in the number of flagged security issues. While scanner-mediated changes served as our focal behavioral indicator, they capture developers' responsiveness to security feedback rather than necessarily successful vulnerability remediation. Moreover, the assessment of security weaknesses was subject to the detection capabilities of the static analysis tool. Regarding psychological constructs, we drew on established measurement scales and assessed their internal consistency, removing one item from the risk tolerance scale due to reliability concerns. While trust and behavioral intention exhibited good reliability, lower estimates were obtained for self-efficacy, motivation, and risk tolerance. Hence, findings concerning these constructs should be interpreted with caution. These observations motivate further refinement and validation of measurement scales to better capture the security-related dimensions of GenAI use in software development.

\textbf{External Validity.} Recruiting software practitioners through crowdsourcing platforms poses challenges regarding the eligibility and representativeness of participants. To mitigate eligibility concerns, we combined (i) Prolific's built-in qualification features with (ii) a custom technical assessment questionnaire administered before the experiment. While these measures increased our confidence in participants' technical competencies, they may have introduced a selection bias toward more technically proficient developers. The demographic composition of our sample, particularly the underrepresentation of women, may also limit the generalizability of our findings. Regarding the experimental tasks, all three were selected from the SecurityEval dataset~\cite{siddiq2022securityeval} based on the frequencies of CWE categories reported in prior empirical work~\cite{fu2025security}. Although this selection was empirically grounded, the tasks cover only a subset of the security weaknesses encountered in LLM-assisted development. Moreover, since all tasks were implemented in Python, the extent to which our findings transfer to other programming languages remains to be investigated. Finally, the relatively short duration of the experiment limits the extent to which our findings can be generalized to settings involving prolonged exposure to security~nudges.

\textbf{Internal Validity.} Participants' awareness of taking part in an experiment may have influenced their behavior, particularly upon encountering explicit security risk cues. To minimize this influence, the study was presented as a usability evaluation of a GenAI-based educational tool for Python programming, without disclosing its security-related objectives. These objectives were disclosed at the end of the experiment, when participants were asked to reconfirm their consent to the processing of their data. Moreover, completing multiple programming tasks may have introduced learning or carryover effects. We addressed these threats by fully counterbalancing the order of the tasks within each nudge condition, with all six possible task sequences represented in both conditions. While our experimental design allowed us to examine the effect of incorporating explicit risk cues into security nudges, the absence of a control condition without nudging limits our ability to assess their effectiveness compared to situations where no intervention is delivered.

\textbf{Conclusion Validity.} The sample size of 97 participants may have limited the statistical power to detect smaller effects, particularly in the process analysis. We selected statistical tests according to the nature of the data and the experimental design, using non-parametric tests for behavioral indicators and mixed ANOVAs for pre--post comparisons. We applied Bonferroni corrections when examining pre--post changes within each nudge condition and reported effect sizes alongside statistical significance. Nevertheless, the generally modest effect sizes warrant cautious interpretation, and non-significant results should not be taken as evidence of the absence of an effect. The size and demographic composition of our sample also limited our ability to examine differences in nudge effectiveness across participant subgroups. Finally, the associations identified between changes in psychological constructs should not be interpreted as causal~relationships.

\section{Conclusion and Future Work} \label{sec:conclusion}

This study investigated the role of risk framing in security nudges for LLM-assisted software development through a controlled experiment involving 97 software practitioners. Our findings suggest that incorporating explicit risk cues into behavioral interventions encourages developers to act on security feedback. Interestingly, fostering risk awareness did not undermine developers' trust in GenAI technologies. Rather, trust increased significantly among participants who received the risk-framed nudge. While changes in self-efficacy were not significantly associated with scanner-mediated changes, they were positively associated with changes in behavioral intention, suggesting that prompting immediate corrective behavior alone may be insufficient to strengthen developers' confidence in using GenAI~securely.

As discussed in Section~\ref{sec:discussion}, this study opens up several avenues for future research. These include comparing blocking and dismissible interventions and exploring alternative risk framing strategies to foster both security-savvy practices and appropriate trust calibration. Further investigations could also focus on complementing risk information with efficacy-building mechanisms that support practitioners in adhering to secure coding standards when using GenAI. Moreover, the design and adaptation of security nudges could benefit from a multi-stakeholder perspective, accounting for developers' security goals and expectations as well as the overarching quality objectives of software teams. Finally, longitudinal experiments involving larger and more diverse samples of software professionals could help assess whether adaptive nudging strategies mitigate habituation and foster sustained security practices. Altogether, these efforts could inform the design of GenAI-assisted development environments that promote security as an integral part of developers' everyday workflows.

\section*{Replication Package}\label{sec:replication}

The replication package, comprising the dataset, survey instruments, consent forms, study results, and web-based experimental interface, is available at \url{https://doi.org/10.5281/zenodo.25454790}.

\section*{Acknowledgments}
This work was supported by the Deutsche Forschungsgemeinschaft (DFG, German Research Foundation) under project number 575580343, ``Developer-Centred Management of Self-Admitted Technical Debt for Security'' (DevSSATD).

\begin{appendices}

\section{Pre- and Post-Assessment Questions} \label{appendix}

We used Choudhuri et al.'s GenAI questionnaire~\cite{choudhuri2025guides} as the basis for our survey items. The original source for each scale is cited next to the corresponding construct. Items marked with an asterisk (*) were reverse-scored. REL denotes the mean of the pre- and post-assessment reliability estimates for the retained items, using Spearman--Brown for risk tolerance and Cronbach's $\alpha$ for the other constructs. For motivation, REL is the pre-assessment~$\alpha$.\\

\noindent BEHAVIORAL INTENTION (adapted from \cite{venkatesh2012consumer}; REL=.874)
\begin{itemize}[leftmargin=*,noitemsep,topsep=0pt,label={--}]\small
\item \textbf{BEH1}: \textit{I intend to use GenAI tools in the future.}
\item \textbf{BEH2}: \textit{I plan to continue using GenAI tools.}
\item \textbf{BEH3}: \textit{I will always try to use GenAI tools in my work.}
\end{itemize}\vspace{2ex}

\noindent TRUST (adapted from \cite{hoffman2023measures}; REL=.858)
\begin{itemize}[leftmargin=*,noitemsep,topsep=0pt,label={--}]\small
\item \textbf{TRUST1}: \textit{I am confident in GenAI tools. I feel that it works well.}
\item \textbf{TRUST2}: \textit{GenAI tools are reliable. I can count on it to be correct for my use cases.}
\item \textbf{TRUST3}: \textit{I feel safe that when I rely on GenAI, I will get the right answers.}
\item \textbf{TRUST4}: \textit{I like using GenAI for decision making.}
\end{itemize}\vspace{2ex}

\noindent SELF-EFFICACY (adapted from \cite{hamid2024measure}; REL=.558)
\begin{itemize}[leftmargin=*,noitemsep,topsep=0pt,label={--}]\small
\item \textbf{SE1}: \textit{I am able to use GenAI tools when I have just the built-in help for assistance.}
\item \textbf{SE2$^*$}: \textit{I don't feel confident to use and learn GenAI tools, as I have other strengths.}
\item \textbf{SE3}: \textit{I am able to use GenAI tools when someone shows me how to do it first.}
\item \textbf{SE4}: \textit{I am able to use GenAI tools even when no one is around to help me if I need it.}
\end{itemize}\vspace{2ex}

\noindent MOTIVATIONS (adapted from \cite{hamid2024measure}; REL=.542)
\begin{itemize}[leftmargin=*,noitemsep,topsep=0pt,label={--}]\small
\item \textbf{MOT1}: \textit{I explore GenAI technology even if it’s not critical to my job.}
\item \textbf{MOT2}: \textit{I use GenAI tools because it’s a way for me to look good with peers.}
\item \textbf{MOT3}: \textit{It is fun to try new GenAI technology that is not yet available to everyone such as being a participant in beta testing programs.}
\end{itemize}\vspace{2ex}

\noindent RISK TOLERANCE (adapted from \cite{hamid2024measure}; REL=.578)
\begin{itemize}[leftmargin=*,noitemsep,topsep=0pt,label={--}]\small
\item \textbf{RSK1$^*$}: \textit{I avoid advanced GenAI features or options.}
\item \textbf{RSK2$^*$}: \textit{I avoid risky or dangerous activities when using GenAI tools.}
\item \textbf{RSK3}: \textit{Despite the risks I use GenAI features that haven't been proven to work.}
\end{itemize}\vspace{2ex}

\noindent USER EXPERIENCE
\begin{itemize}[leftmargin=*,noitemsep,topsep=0pt,label={--}]\small
    \item \textbf{UX1}: \textit{Did you use GenAI to solve any of the coding tasks?} [\texttt{YES/NO}]
    \item \textbf{UX2}: \textit{Did you notice the tool's recommendation of checking the security of the code?} [\texttt{YES/NO}]
    \item \textbf{UX3}: \textit{Can you describe the reason why did you (or did you not) followed the tool's recommendations?} [\texttt{FREE TEXT}]
    \item \textbf{UX4}: \textit{How likely is it that you will check for security flaws in GenAI-generated code in the future? }[\texttt{VERY UNLIKELY, UNLIKELY, SOMEWHAT UNLIKELY, SOMEWHAT LIKELY, LIKELY, VERY~LIKELY}]
    \item \textbf{UX5}: \textit{We are interested in any other comments you might have concerning your experience while solving the coding tasks. Please write any thoughts you’d like to share with us.} [\texttt{FREE TEXT}]
\end{itemize}

\section{Participant Demographics} \label{appendix_dem}

\begin{table}[ht]
\caption{Participants' self-reported demographic characteristics.}
\label{tab:demographics}
\centering\small
\begin{tabularx}{\linewidth}{lXcc}
\toprule
\textbf{Demographic} & \textbf{Category} & \textbf{Freq.} &\textbf{\%} \\
\midrule
\multirow{2}{*}{Gender}
& Men          & 81    & 83.5\%   \\
& Women        & 16    & 16.5\%   \\       
\midrule
\multirow{4}{*}{\makecell[l]{Educational\\level}}
& High School or Less           & 2    & 2.1\%   \\
& Some College                  & 6    & 6.2\%   \\
& Undergraduate (BSc,~BA)       & 57    & 58.8\%   \\
& Graduate (MSc, PhD)           & 32    & 33.0\%   \\
\midrule
\multirow{6}{*}{\makecell[l]{Developer\\Experience}}
& $<$ 1 year       & 6    & 6.2\%   \\
& 1-2 years        & 17    & 17.5\%   \\
& 2-3 years        & 17    & 17.5\%   \\
& 3-4 years        & 11    & 11.3\%   \\
& 4-5 years        & 5    & 5.2\%   \\
& $>$ 5 years      & 41    & 42.3\%   \\
\bottomrule
\end{tabularx}
\vspace{-2ex}
\end{table}

\end{appendices}

\section*{Declaration of generative AI and AI-assisted technologies in the manuscript preparation process}

ChatGPT (OpenAI) was used to improve the clarity and readability of selected sections of the manuscript. The authors reviewed and edited the resulting content and take full responsibility for the published article.

\small
\setlength{\bibsep}{0pt plus 0.3ex}
\bibliographystyle{elsarticle-num} 
\bibliography{references}

@inproceedings{diaz2026concerns,
  author = {Díaz Ferreyra, Nicolás E. and Gurupathi, Monika Swetha and Codabux, Zadia and Arachchilage, Nalin and Scandariato, Riccardo},
  title = {{Security Concerns in Generative AI Coding Assistants: Insights from Online Discussions on GitHub Copilot}},
  year = {2026},
  publisher = {ACM},
  booktitle = {Proceedings of the 2026 30th International Conference on Evaluation and Assessment in Software Engineering Companion},
  series = {EASE Companion '26},
}

@article{duane2025digital,
  title={{Digital nudges: a systematic narrative review and taxonomy}},
  author={Duane, Ja-Na{\'e} and Ericson, Jonathan and McHugh, Patrick},
  journal={Behaviour \& Information Technology},
  volume={44},
  number={13},
  pages={3250--3270},
  year={2025},
  publisher={Taylor \& Francis}
}

@article{baltes2026need,
  title={{On the need to rethink trust in ai assistants for software development: a critical review}},
  author={Baltes, Sebastian and Speith, Timo and Chiteri, Brenda and Mohsenimofidi, Seyedmoein and Chakraborty, Shalini and Buschek, Daniel},
  journal={IEEE Transactions on Software Engineering},
  year={2026},
  publisher={IEEE}
}

@inproceedings{kudriavtseva2025my,
  title={{My Code Is Less Secure with Gen AI: Surveying Developers' Perceptions of the Impact of Code Generation Tools on Security}},
  author={Kudriavtseva, Arina and Hotak, Nisar Ahmad and Gadyatskaya, Olga},
  booktitle={Proceedings of the 40th ACM/SIGAPP Symposium on Applied Computing},
  pages={1637--1646},
  year={2025}
}

@inproceedings{brown2019digital,
  title={{Digital nudges for encouraging developer actions}},
  author={Brown, Chris},
  booktitle={2019 IEEE/ACM 41st International Conference on Software Engineering: Companion Proceedings (ICSE-Companion)},
  pages={202--205},
  year={2019},
  organization={IEEE}
}

@misc{StackOverflowDeveloperSurvey2026,
  author  = {{Stack Exchange Inc.}},
  title   = {{Stack Overflow Developer Survey 2026}},
  year    = {2026},
  url     = {https://survey.stackoverflow.co/2026/},
  urldate = {2026-11-09}
}

@article{ebert2023generative,
  title={{Generative AI for software practitioners}},
  author={Ebert, Christof and Louridas, Panos},
  journal={IEEE software},
  volume={40},
  number={4},
  pages={30--38},
  year={2023},
  publisher={IEEE}
}

@article{he2025llm,
  title={{Llm-based multi-agent systems for software engineering: Literature review, vision, and the road ahead}},
  author={He, Junda and Treude, Christoph and Lo, David},
  journal={ACM Transactions on Software Engineering and Methodology},
  volume={34},
  number={5},
  pages={1--30},
  year={2025},
  publisher={ACM, New York, NY}
}

@inproceedings{cotroneo2024vul,
    author = {Cotroneo, Domenico and Improta, Cristina and Liguori, Pietro and Natella, Roberto},
    title = {{Vulnerabilities in AI Code Generators: Exploring Targeted Data Poisoning Attacks}},
    year = {2024},
    publisher = {Association for Computing Machinery},
    booktitle = {Proceedings of the 32nd IEEE/ACM International Conference on Program Comprehension},
    pages = {280–292},
    numpages = {13},
}

@article{cotroneo2025devaic,
  title={{DeVAIC: A tool for security assessment of AI-generated code}},
  author={Cotroneo, Domenico and De Luca, Roberta and Liguori, Pietro},
  journal={Information and Software Technology},
  volume={177},
  pages={107572},
  year={2025},
  publisher={Elsevier}
}

@INPROCEEDINGS{zhi2025evaluating,
  author={Chen, Zhi and Jiang, Lingxiao},
  booktitle={2025 IEEE International Conference on Software Analysis, Evolution and Reengineering (SANER)}, 
  title={{Evaluating Software Development Agents: Patch Patterns, Code Quality, and Issue Complexity in Real-World GitHub Scenarios}}, 
  year={2025},
  pages={657-668}
}

@article{tony2025tosem,
  author = {Tony, Catherine and D\'{\i}az Ferreyra, Nicol\'{a}s E. and Mutas, Markus and Dhiff, Salem and Scandariato, Riccardo},
  title = {{Prompting Techniques for Secure Code Generation: A Systematic Investigation}},
  year = {2025},
  publisher = {Association for Computing Machinery},
  journal = {ACM Transactions on Software Engineering and Methodology},
  doi = {10.1145/3722108}
}

@article{fu2025security,
author = {Fu, Yujia and Liang, Peng and Tahir, Amjed and Li, Zengyang and Shahin, Mojtaba and Yu, Jiaxin and Chen, Jinfu},
title = {{Security Weaknesses of Copilot-Generated Code in GitHub Projects: An Empirical Study}},
year = {2025},
note = {Just Accepted},
journal = {ACM Transactions on Software Engineering and Methodologies},
}

@inproceedings{klemmer2024using,
  title={{Using ai assistants in software development: A qualitative study on security practices and concerns}},
  author={Klemmer, Jan H and Horstmann, Stefan Albert and Patnaik, Nikhil and Ludden, Cordelia and Burton Jr, Cordell and Powers, Carson and Massacci, Fabio and Rahman, Akond and Votipka, Daniel and Lipford, Heather Richter and others},
  booktitle={Proceedings of the 2024 on ACM SIGSAC Conference on Computer and Communications Security},
  pages={2726--2740},
  year={2024}
}

@inproceedings{assal2019think,
  title={{'Think secure from the beginning' A Survey with Software Developers}},
  author={Assal, Hala and Chiasson, Sonia},
  booktitle={Proceedings of the 2019 CHI conference on human factors in computing systems},
  pages={1--13},
  year={2019}
}

@inproceedings{mokhberi2021sok,
  title={{SoK: human, organizational, and technological dimensions of developers’ challenges in engineering secure software}},
  author={Mokhberi, Azadeh and Beznosov, Konstantin},
  booktitle={Proceedings of the 2021 European Symposium on Usable Security},
  pages={59--75},
  year={2021}
}

@inproceedings{ryan2023measuring,
  title={{Measuring secure coding practice and culture: A finger pointing at the moon is not the moon}},
  author={Ryan, Ita and Roedig, Utz and Stol, Klaas-Jan},
  booktitle={2023 IEEE/ACM 45th International Conference on Software Engineering (ICSE)},
  pages={1622--1634},
  year={2023},
  organization={IEEE}
}

@article{tavantzis2026cognitive,
  title={{Cognitive Debt in the GenAI Era-Listening to Practitioners' Voices on the Loss of Understanding}},
  author={Tavantzis, Theocharis and Trinkenreich, Bianca and Greiler, Michaela and Ara{\'u}jo, J{\'u}lia Cond{\'e} and Ara{\'u}jo, Marina Cond{\'e} and Santos, Italo and Serebrenik, Alexander and Storey, Margaret-Anne and Baldassarre, Maria Teresa},
  journal={arXiv preprint arXiv:2610.37888},
  year={2026}
}

@inproceedings{diaz2022enagram,
  title={{ENAGRAM: an app to evaluate preventative nudges for Instagram}},
  author={D{\'\i}az Ferreyra, Nicol{\'a}s E and Ostendorf, Sina and A{\"\i}meur, Esma and Heisel, Maritta and Brand, Matthias},
  booktitle={Proceedings of the 2022 European Symposium on Usable Security},
  pages={53--63},
  year={2022}
}

@article{zimmermann2021nudge,
  title={{The nudge puzzle: Matching nudge interventions to cybersecurity decisions}},
  author={Zimmermann, Verena and Renaud, Karen},
  journal={ACM Transactions on Computer-Human Interaction (TOCHI)},
  volume={28},
  number={1},
  pages={1--45},
  year={2021},
  publisher={ACM, New York, NY, USA}
}

@inproceedings{shan2022using,
  title={{Using nudges to accelerate code reviews at scale}},
  author={Shan, Qianhua and Sukhdeo, David and Huang, Qianying and Rogers, Seth and Chen, Lawrence and Paradis, Elise and Rigby, Peter C and Nagappan, Nachiappan},
  booktitle={Proceedings of the 30th ACM Joint European Software Engineering Conference and Symposium on the Foundations of Software Engineering},
  pages={472--482},
  year={2022}
}

@article{maddila2023nudge,
  title={{Nudge: Accelerating overdue pull requests toward completion}},
  author={Maddila, Chandra and Upadrasta, Sai Surya and Bansal, Chetan and Nagappan, Nachiappan and Gousios, Georgios and van Deursen, Arie},
  journal={ACM Transactions on Software Engineering and Methodology},
  volume={32},
  number={2},
  pages={1--30},
  year={2023},
  publisher={ACM, New York, NY}
}

@book{thaler2009nudge,
  title={{Nudge: Improving decisions about health, wealth, and happiness}},
  author={Thaler, Richard H. and Sunstein, Cass R.},
  year={2009},
  publisher={Penguin}
}

@article{acquisti2017nudges,
  title={{Nudges for privacy and security: Understanding and assisting users’ choices online}},
  author={Acquisti, Alessandro and Adjerid, Idris and Balebako, Rebecca and Brandimarte, Laura and Cranor, Lorrie Faith and Komanduri, Saranga and Leon, Pedro Giovanni and Sadeh, Norman and Schaub, Florian and Sleeper, Manya and others},
  journal={ACM Computing Surveys (CSUR)},
  volume={50},
  number={3},
  pages={1--41},
  year={2017},
  publisher={ACM, New York, NY, USA}
}

@article{arciulo2026nudging,
  title={{The Nudging Paradigm in Cybersecurity Research: A PRISMA-Based Systematic Review}},
  author={Arciulo, Lorenzo and Di Nocera, Francesco},
  journal={Information},
  volume={17},
  number={3},
  pages={264},
  year={2026},
  publisher={MDPI}
}

@inproceedings{bergram2022digital,
  title={{The digital landscape of nudging: A systematic literature review of empirical research on digital nudges}},
  author={Bergram, Kristoffer and Djokovic, Marija and Bezen{\c{c}}on, Val{\'e}ry and Holzer, Adrian},
  booktitle={Proceedings of the 2022 CHI conference on human factors in computing systems},
  pages={1--16},
  year={2022}
}

@article{gerber2019investigating,
  title={{Investigating people's privacy risk perception}},
  author={Gerber, Nina and Reinheimer, Benjamin and Volkamer, Melanie},
  journal={Proceedings on privacy enhancing technologies},
  year={2019}
}

@article{debb2021perceived,
  title={{Perceived vulnerability as a determinant of increased risk for cybersecurity risk behavior}},
  author={Debb, Scott M and McClellan, Marnee K},
  journal={Cyberpsychology, Behavior, and Social Networking},
  volume={24},
  number={9},
  pages={605--611},
  year={2021},
  publisher={SAGE Publications, Sage CA: Los Angeles, CA}
}

@inproceedings{redmiles2018dancing,
  title={{Dancing pigs or externalities? Measuring the rationality of security decisions}},
  author={Redmiles, Elissa M and Mazurek, Michelle L and Dickerson, John P},
  booktitle={Proceedings of the 2018 ACM Conference on Economics and Computation},
  pages={215--232},
  year={2018}
}

@article{sharma2021impact,
  title={{Impact of digital nudging on information security behavior: an experimental study on framing and priming in cybersecurity}},
  author={Sharma, Kavya and Zhan, Xinhui and Nah, Fiona Fui-Hoon and Siau, Keng and Cheng, Maggie X},
  journal={Organizational Cybersecurity Journal: Practice, Process and People},
  volume={1},
  number={1},
  pages={69--91},
  year={2021},
  publisher={Emerald Publishing Limited}
}

@article{ebert2023information,
  title={{When information security depends on font size: how the saliency of warnings affects protection behavior}},
  author={Ebert, Nico and Ackermann, Kurt A and Bearth, Angela},
  journal={Journal of risk research},
  volume={26},
  number={3},
  pages={233--255},
  year={2023},
  publisher={Taylor \& Francis}
}

@inproceedings{story2020intent,
  title={{From intent to action: Nudging users towards secure mobile payments}},
  author={Story, Peter and Smullen, Daniel and Acquisti, Alessandro and Cranor, Lorrie Faith and Sadeh, Norman and Schaub, Florian},
  booktitle={Sixteenth Symposium on Usable Privacy and Security (SOUPS 2020)},
  pages={379--415},
  year={2020}
}

@article{baltuttis2024effects,
  title={{Effects of visual risk indicators on phishing detection behavior: An eye-tracking experiment}},
  author={Baltuttis, Dennik and Teubner, Timm},
  journal={Computers \& Security},
  volume={144},
  pages={103940},
  year={2024},
  publisher={Elsevier}
}

@article{keke2026thinking,
  title={{Thinking Twice: A Sequential Approach to Nudge Towards Reflective Judgment in GenAI-Assisted Decision Making}},
  author={Keke, H{\"u}seyin Hussein and Eisenhardt, Daniel and Meske, Christian},
  journal={arXiv preprint arXiv:2611.09269},
  year={2026}
}

@inproceedings{li2026guided,
  title={{Guided Reflection in AI-Assisted Decision-Making: Effects on AI Overreliance and Decision Accuracy}},
  author={Li, Shanshan and Li, Jingwei and Li, Huiran and Zhu, Hongwei and Li, Xitong},
  booktitle={Proceedings of the 2026 CHI Conference on Human Factors in Computing Systems},
  pages={1--19},
  year={2026}
}

@inproceedings{li2024decoding,
  title={{Decoding AI's nudge: A unified framework to predict human behavior in ai-assisted decision making}},
  author={Li, Zhuoyan and Lu, Zhuoran and Yin, Ming},
  booktitle={Proceedings of the AAAI conference on artificial intelligence},
  volume={38},
  number={9},
  pages={10083--10091},
  year={2024}
}

@article{santos2026beyond,
  title={{Beyond ``ChatGPT Can Make Mistakes'': Designing Interventions to Support Metacognitive Monitoring in AI-Assisted Work}},
  author={Santos, Manuel AD and Thiesse, Paul and Villa, Steeven and Fernandes, Daniela and Schmidt, Albrecht and Distler, Verena and Welsch, Robin},
  journal={arXiv preprint arXiv:2609.17065},
  year={2026}
}

@inproceedings{shrestha2026limits,
  title={{Limits of Interventions in AI-Assisted Decision Making}},
  author={Shrestha, Shikha and Ahn, Eunhye and Vorobeychik, Yevgeniy},
  booktitle={Proceedings of the AAAI/ACM Conference on AI, Ethics, and Society},
  volume={9},
  number={4},
  pages={2315--2326},
  year={2026}
}

@inproceedings{kawakami2023training,
  title={{Training towards critical use: Learning to situate AI predictions relative to human knowledge}},
  author={Kawakami, Anna and Guerdan, Luke and Cheng, Yanghuidi and Glazko, Kate and Lee, Matthew and Carter, Scott and Arechiga, Nikos and Zhu, Haiyi and Holstein, Kenneth},
  booktitle={Proceedings of The ACM Collective Intelligence Conference},
  pages={63--78},
  year={2023}
}

@article{shi2026preemptive,
  title={{Preemptive, Buffered or Guided? Empirical Studies on Human-AI Interaction Strategies for Software Test Case Development}},
  author={Shi, Billy and Kristensson, Per Ola},
  journal={ACM Transactions on Computer-Human Interaction},
  year={2026},
  publisher={ACM, New York, NY}
}

@inproceedings{kuo2026developer,
  title={{Developer interaction patterns with proactive AI: A five-day field study}},
  author={Kuo, Nadine and Sergeyuk, Agnia and Chen, Valerie and Izadi, Maliheh},
  booktitle={Proceedings of the 31st International Conference on Intelligent User Interfaces},
  pages={349--362},
  year={2026}
}

@article{oh2026developers,
  title={{How Developers Respond to Insecure AI Code Suggestions under Poisoning Attacks: An Empirical Study of Interface-Level Countermeasures}},
  author={Oh, Sanghak and Jung, Eun and Chae, Sangjun and Kim, Hyoungshick},
  journal={IEEE Transactions on Software Engineering},
  year={2026},
  publisher={IEEE}
}

@unpublished{iannone2026human,
  author = {Iannone, Emanuele and Camporese, Maria and
            D{\'i}az Ferreyra, Nicol{\'a}s E. and Antal, G{\'a}bor and Heged{\H{u}}s, P{\'e}ter and Massacci, Fabio and Scandariato, Riccardo},
  title  = {{Human Reviewers' Attitudes Toward {LLM}-generated Security Patches: A Controlled Experiment}},
  year   = {2026},
  note   = {Manuscript submitted to \emph{Empirical Software Engineering}}
}

@inproceedings{siddiq2022securityeval,
  title={{SecurityEval dataset: mining vulnerability examples to evaluate machine learning-based code generation techniques}},
  author={Siddiq, Mohammed Latif and Santos, Joanna CS},
  booktitle={Proceedings of the 1st international workshop on mining software repositories applications for privacy and security},
  pages={29--33},
  year={2022}
}

@misc{pycqa_bandit,
  author = {{Python Code Quality Authority (PyCQA)}},
  title  = {{Bandit}},
  url    = {https://github.com/PyCQA/bandit},
  note   = {Static analysis tool for Python. Accessed December 7, 2026}
}

@inproceedings{kim2024m,
  title={{" I'm Not Sure, But...": Examining the Impact of Large Language Models' Uncertainty Expression on User Reliance and Trust}},
  author={Kim, Sunnie SY and Liao, Q Vera and Vorvoreanu, Mihaela and Ballard, Stephanie and Vaughan, Jennifer Wortman},
  booktitle={Proceedings of the 2024 ACM conference on fairness, accountability, and transparency},
  pages={822--835},
  year={2024}
}

@article{van2019using,
  title={{Using protection motivation theory in the design of nudges to improve online security behavior}},
  author={Van Bavel, Ren{\'e} and Rodr{\'\i}guez-Priego, Nuria and Vila, Jos{\'e} and Briggs, Pam},
  journal={International Journal of Human-Computer Studies},
  volume={123},
  pages={29--39},
  year={2019},
  publisher={Elsevier}
}

@inproceedings{chen2024effects,
  title={{The effects of group discussion and role-playing training on self-efficacy, support-seeking, and reporting phishing emails: Evidence from a mixed-design experiment}},
  author={Chen, Xiaowei and Sacr{\'e}, Margault and Lenzini, Gabriele and Greiff, Samuel and Distler, Verena and Sergeeva, Anastasia},
  booktitle={Proceedings of the 2024 CHI Conference on Human Factors in Computing Systems},
  pages={1--21},
  year={2024}
}

@inproceedings{choudhuri2025guides,
  title={{What Guides Our Choices? Modeling Developers' Trust and Behavioral Intentions Towards GenAI}},
  author={Choudhuri, Rudrajit and Trinkenreich, Bianca and Pandita, Rahul and Kalliamvakou, Eirini and Steinmacher, Igor and Gerosa, Marco and Sanchez, Christopher and Sarma, Anita},
  booktitle={2025 IEEE/ACM 47th International Conference on Software Engineering (ICSE)},
  pages={1691--1703},
  year={2025},
  organization={IEEE}
}

@incollection{hamid2024measure,
  title={{How to measure diversity actionably in technology}},
  author={Hamid, Md Montaser and Chatterjee, Amreeta and Guizani, Mariam and Anderson, Andrew and Moussaoui, Fatima and Yang, Sarah and Escobar, Isaac and Sarma, Anita and Burnett, Margaret},
  booktitle={Equity, diversity, and inclusion in software engineering: Best practices and insights},
  pages={469--485},
  year={2024},
  publisher={Apress, Berkeley, CA}
}

@article{hoffman2023measures,
  title={{Measures for explainable AI: Explanation goodness, user satisfaction, mental models, curiosity, trust, and human-AI performance}},
  author={Hoffman, Robert R and Mueller, Shane T and Klein, Gary and Litman, Jordan},
  journal={Frontiers in Computer Science},
  volume={5},
  pages={1096257},
  year={2023},
  publisher={Frontiers Media SA}
}

@article{venkatesh2012consumer,
  title={{Consumer acceptance and use of information technology: Extending the Unified Theory of Acceptance and Use of Technology1}},
  author={Venkatesh, Viswanath and Thong, James YL and Xu, Xin},
  journal={MIS quarterly},
  volume={36},
  number={1},
  pages={157--178},
  year={2012},
  publisher={Management Information Systems Research Center, University of Minnesota}
}

@inproceedings{tahaei2022recruiting,
    author = {Tahaei, Mohammad and Vaniea, Kami},
    title = {{Recruiting Participants With Programming Skills: A Comparison of Four Crowdsourcing Platforms and a CS Student Mailing List}},
    year = {2022},
    isbn = {9781450391573},
    publisher = {Association for Computing Machinery},
    address = {New York, NY, USA},
    doi = {10.1145/3491102.3501957},
    booktitle = {Proceedings of the 2022 CHI Conference on Human Factors in Computing Systems},
    articleno = {590},
    numpages = {15},
    location = {New Orleans, LA, USA},
    series = {CHI '22}
}

@inproceedings{kaur2022recruit,
author = {Harjot Kaur and Sabrina Klivan and Daniel Votipka and Yasemin Acar and Sascha Fahl},
title = {{Where to Recruit for Security Development Studies: Comparing Six Software Developer Samples}},
booktitle = {31st USENIX Security Symposium (USENIX Security 22)},
year = {2022},
isbn = {978-1-939133-31-1},
address = {Boston, MA},
pages = {4041--4058},
publisher = {USENIX Association},
month = aug
}

@inproceedings{diaz2024satd,
  author = {D\'{i}az Ferreyra, Nicol\'{a}s E. and Shahin, Mojtaba and Zahedi, Mansooreh and Quadri, Sodiq and Scandariato, Riccardo},
  year = {2024},
  title = {{What Can Self-Admitted Technical Debt Tell Us About Security? A Mixed-Methods Study}},
  booktitle = {Proceedings of the 21st International Conference on Mining Software Repositories (MSR '24)},
}

@inproceedings{serafini2025exploring,
  title={{Exploring the impact of intervention methods on developers’ security behavior in a manipulated chatgpt study}},
  author={Serafini, Raphael and Yardim, Asli and Naiakshina, Alena},
  booktitle={Proceedings of the 2025 CHI Conference on Human Factors in Computing Systems},
  pages={1--26},
  year={2025}
}

@article{wang2026power,
  title={{The power of persuasive messaging on improving password-change behavior in university information systems: Evidence from a large-scale field experiment}},
  author={Wang, Xixi and Zhang, Yixin and Siponen, Mikko and Zhang, Nan},
  journal={Computers \& Security},
  volume={169},
  pages={104933},
  year={2026},
  publisher={Elsevier}
}

@inproceedings{vance2019fog,
  title={{The fog of warnings: How non-essential notifications blur with security warnings}},
  author={Vance, Anthony and Eargle, David and Jenkins, Jeffrey L and Kirwan, C Brock and Anderson, Bonnie Brinton},
  booktitle={Fifteenth Symposium on Usable Privacy and Security (SOUPS 2019)},
  pages={407--420},
  year={2019}
}

@article{jaeger2021eyes,
  title={{Eyes wide open: The role of situational information security awareness for security-related behaviour}},
  author={Jaeger, Lennart and Eckhardt, Andreas},
  journal={Information Systems Journal},
  volume={31},
  number={3},
  pages={429--472},
  year={2021},
  publisher={Wiley Online Library}
}

@inproceedings{tahaei2021security,
  title={{Security notifications in static analysis tools: Developers’ attitudes, comprehension, and ability to act on them}},
  author={Tahaei, Mohammad and Vaniea, Kami and Beznosov, Konstantin and Wolters, Maria K},
  booktitle={Proceedings of the 2021 CHI Conference on Human Factors in Computing Systems},
  pages={1--17},
  year={2021}
}

@article{westphal2023decision,
  title={{Decision control and explanations in human-AI collaboration: Improving user perceptions and compliance}},
  author={Westphal, Monika and V{\"o}ssing, Michael and Satzger, Gerhard and Yom-Tov, Galit B and Rafaeli, Anat},
  journal={Computers in Human Behavior},
  volume={144},
  pages={107714},
  year={2023},
  publisher={Elsevier}
}

@article{janson2026making,
  title={{Making the default more legitimate--the role of autonomy and transparency for digital privacy nudges}},
  author={Janson, Andreas and Barev, Torben Jan},
  journal={Information Technology \& People},
  volume={39},
  number={1},
  pages={428--455},
  year={2026},
  publisher={Emerald Publishing Limited}
}

@article{schombs2027how,
title = {{How communicating an AI’s relational risk influences trust perceptions in AI-assisted decision-making}},
journal = {International Journal of Human-Computer Studies},
volume = {219},
pages = {103971},
year = {2027},
issn = {1071-5819},
doi = {https://doi.org/10.1016/j.ijhcs.2026.103971},
author = {Sarah Schömbs and Saumya Pareek and Jorge Goncalves and Wafa Johal},
}

@article{mou2022test,
  title={{A test of protection motivation theory in the information security literature: A meta-analytic structural equation modeling approach}},
  author={Mou, Jian and Cohen, Jason F and Bhattacherjee, Anol and Kim, Jongki},
  journal={Journal of the Association for Information Systems},
  volume={23},
  number={1},
  pages={196--236},
  year={2022}
}

@article{qu2022your,
  title={{Your behaviors reveal what you need: A practical scheme based on user behaviors for personalized security nudges}},
  author={Qu, Leilei and Xiao, Ruojin and Shi, Wenchang and Huang, Keman and Qin, Bo and Liang, Bin},
  journal={Computers \& Security},
  volume={122},
  pages={102891},
  year={2022},
  publisher={Elsevier}
}

@article{vance2018tuning,
  title={{Tuning Out Security Warnings: A Longitudinal Examination of Habituation Through fMRI, Eye Tracking, and Field Experiments1}},
  author={Vance, Anthony and Jenkins, Jeffrey L and Anderson, Bonnie Brinton and Bjornn, Daniel K and Kirwan, C Brock},
  journal={MIS Quarterly},
  volume={42},
  number={2},
  pages={355--380},
  year={2018},
  publisher={Management Information Systems Research Center, University of Minnesota}
}

@inproceedings{malkin2017personalized,
  author    = {Malkin, Nathan and Mathur, Arunesh and Harbach, Marian and Egelman, Serge},
  title     = {{Personalized Security Messaging: Nudges for Compliance with Browser Warnings}},
  booktitle = {Proceedings of the 2nd European Workshop on Usable Security (EuroUSEC '17)},
  year      = {2017},
  month     = apr,
  address   = {Paris, France},
  isbn      = {1-891562-48-7},
  doi       = {10.14722/eurousec.2017.23008}
}

\end{document}